\documentclass{article}

\usepackage{arxiv}

\usepackage{subcaption}

\usepackage{url}

\usepackage{rotating} 

\AtBeginDocument{%
  }

\usepackage[utf8]{inputenc}
\usepackage[T1]{fontenc}

\usepackage{algorithm}
\usepackage{algorithmicx}
\usepackage{algcompatible}
\usepackage{amssymb}
\usepackage{caption}

\usepackage[svgnames,dvipsnames]{xcolor}
\definecolor{Green}{RGB}{0, 110, 0}
\definecolor{Blue}{RGB}{51,31,252}
\let\oldtextcolor\textcolor
\renewcommand{\textcolor}[2]{\textbf{\oldtextcolor{#1}{#2}}}

\usepackage{float}

\usepackage{enumitem}

\usepackage{fancyvrb}

\usepackage{tikz}

\usepackage{amsmath}

\newcommand*\circled[1]{\tikz[baseline=(char.base)]{%
            \node[shape=circle,fill=#1,draw,inner sep=1.5pt] (char) {\phantom{X}};}}

\usepackage{lastpage}

\title{PECO ontology for food safety domain applied in systems automating systematic literature reviews}

\author{
 Radosław Pytlak \\
  Faculty of Mathematics and Information Science\\
  Warsaw University of Technology\\
  ul. Koszykowa 75, Warsaw, 00-662\\ Poland \\ \texttt{radoslaw.pytlak@pw.edu.pl}\\
   \And
Barbara Bukhvalova \\
Norwegian Scientific Committee for Food and Environment,\\
St. Olavs plass 4, Oslo, NO-0130,\\ Poland\\ \texttt{barbara.bukhvalova@vkm.no}\\
  \And
Bartlomiej Fajdek\\
  Faculty of Mechatronics\\
  Warsaw University of Technology\\ św. Andrzeja Boboli 8, Warsaw, 02-525\\ Poland\\
\texttt{bartlomiej.fajdek@pw.edu.pl} \\
  \And
Danica Grahek-Ogden \\
Norwegian Scientific Committee for Food and Environment,\\
St. Olavs plass 4, Oslo, NO-0130,\\ Poland\\ \texttt{danica.grahek-ogden@vkm.no}\\
  \And 
Marek Latuszko \\
  Faculty of Mathematics and Information Science\\
  Warsaw University of Technology\\
  Koszykowa 75, Warsaw, 00-662\\ Poland \\ \texttt{marek.latuszko@gmail.com}\\
   \And
Jacek Postupolski \\
National Institute of Public Health -\\ National Institute of Hygiene \\
ul. Chocimska 24 Warsaw, 00-791, Poland \\  \texttt{jpostupolski@pzh.gov.pl}\\
   \And
Anna Wróblewska \\
  Faculty of Mathematics and Information Science\\
  Warsaw University of Technology\\
  ul. Koszykowa 75, Warsaw, 00-662\\ Poland \\ \texttt{anna.wroblewska1@pw.edu.pl}\\}

\begin{document}

\maketitle

\begin{abstract}
Systematic literature reviews (SLRs) are widely used in human health research. The reviews aim to systematize medical knowledge by formulating specific questions related to human health, identifying literature sources related to these questions, and then synthesizing the collected materials. One of the most important elements of the procedure is the skilful asking of a question that triggers the literature search process and ensures that appropriate sources are found in bibliographic databases that provide an answer to the question. This work focuses on procedures and related tools that facilitate appropriate querying of bibliographic databases. For this purpose, an ontology was built, the concepts of which represent the essential elements of well-formulated questions in systematic literature reviews. It turned out that questions to bibliographic databases given in the form of key expressions connected with logical operators should be structured. This work focuses on one such formalism called PECO in which P represents Population, E – Exposure, C –Comparison/Control, and O – Outcomes. For the PECO framework, an ontology  related to the food safety domain is presented, which together with the proposed application, allow for assigning ontological terms identified in a question to one of the categories of PECO formalism.
\keywords{systematic literature review  \and machine learning in information retrieval \and  PICO/PECO query formulation}
\end{abstract}


%
\thispagestyle{empty}


\section{Introduction}

\subsection{Systematic Literature Reviews}

Much of published medical research requires comparison to all relevant previously published results, i.e., performing a systematic literature review (SLR). The initial search in the literature often identifies many thousands of articles for consideration of relevance. As literature screening typically requires assessment by at least two experts, SLR is a labor-intensive process. According to \cite{bib4}, an experienced reviewer can screen an average of two abstracts per minute. Therefore, if the SLR process is based on 5,000 abstracts, it will require 5 person days (40 hours) of uninterrupted work time. Furthermore, abstracts for difficult topics may need several minutes each to evaluate, which means the estimated screening time has to be increased several times. The initial search results are first screened by abstract and title only. Only a selected few articles are screened as full texts for relevance, internal validity, and quality.

SLRs are basic tools applied in evidence-based medicine (EBM). 
The Cochrane Collaboration organization was established in which more than $15\ 000$ experts are involved \cite{bib5}. The Cochrane Collaboration claims that more than $10000$ SLRs are needed to guarantee that $90\%$ of clinical decisions are evidence-based \cite{bib5}. Furthermore, according to \cite{bib6}, $23\%$ of reviews have to be updated within 2 years.

Therefore, attempts to automate SLR processes are well justified. These efforts rely on the use of machine learning models to determine whether an article can be placed in a group of articles labelled `relevant' or in a group labelled `irrelevant'.


\subsection{Research questions and queries to bibliographic databases}

An essential element of the systematic literature review process is well-constructed questions to bibliographic databases. These questions are in the form of a sequence of keywords connected using the logical operators OR and AND. Suppose that the systematic review is performed in the medical domain, then these keywords should reflect basic medical terms related to the medical issue under consideration, and most often, these are terms identical to the concepts that constitute the classes of medical ontologies, such as MeSH or SNOMED CT.

In \cite{R1995}, it was proposed that clinical questions should contain four autonomous parts: P--Population, I--Intervention, C-- Comparison/Control, and O--Outcomes, in which medical terms should appear. 

The framework PICO is widely used in the context of SLRs; however, other frameworks have also been introduced. 
In \cite{PEDCDR2007}, to determine the possibility of identifying the critical elements of clinical studies, the framework PECODR was proposed in which P stands for Patient-–Population-–Problem, E for Exposure-–Intervention, C for Comparison, O for Outcome, D for Duration and R for Results.

This work is the result of research related to the automation of the systematic literature review process in the food safety field (\cite{pytlak2023}). Although many literature reviews in this field are closely related to human health, many of these are related to environmental effects on human bodies, so we often assess the relationships between exposures and outcomes. In the fields of nutrition, environmental health, and occupational health, the concept of defining a population (including animal species), exposure, comparator and outcomes (PECO) as pillars question is becoming more accepted (\cite{EFSA2010}, \cite{Morgan2016}). 

This paper is devoted to a new ontology that reflects the approach of formulating research questions based on PICO/PECO formalism. At the high level of the ontology tree, we have the fields associated with the required parts of the well-formulated research question: Population, Exposure (Intervention), Comparison, and Outcomes. Then, as children of these concepts, there are concepts from widely used ontologies, in the case of the food safety domain, such as MeSH, SNOMED CT, Foodon, ChEBI, etc. These children are, in fact, parents of other concepts of these ontologies which originate from vertices representing these chosen concepts---these descendants are also included in our ontology. In that way, we build a large PECO (PICO) ontology based on the selected ontologies; however, we do not introduce new axioms to the ontology (some are taken from ontologies being the basis of our ontology), so our ontology does not contain many relations which probably exist between concepts from different ontologies. By creating the ontology in this way, we attempt to classify concepts of the chosen ontologies into four categories defined by concepts: Population, Exposure (Intervention), Comparison, and Outcomes.

Our process of building the PECO ontology consists of two steps. In the first step, experts in the field of food safety identify concepts of ontologies that are supposed to be used in abstract annotations --- these concepts should fulfil the following requirements: they lie in the high level of the tree of considered ontology; they can be associated with one of the four categories. In the second step, we build all paths of ontology trees, which originate at the nodes associated with chosen concepts by experts and terminate at the leaves of ontology trees. Then, all concepts constituting these paths are included in our ontology and are pinned to the categories from which the path on which they lie originates. 
Formally, our ontology has a much more extensive structure, i.e., we pin to nodes of the four categories whole subtrees of ontologies with the relations generated by ontologies axioms.

We have built the PECO ontology with two purposes in mind. First, we want to use it to pick up, in the research question, terms that can be keywords in queries to bibliographic databases organized in such a way that some fields of the PECO formalism are present. Even if we assume that an expert formulated the research question according to the PECO standard, the application based on the PECO ontology will be able to prompt the expert with some synonyms associated with concepts present in the research question (which could be used in queries to bibliographic databases). In the case the research question is not defined according to the PECO rules, the application will identify concepts of ontologies present in the question and suggest to which PECO fields these concepts should be assigned.

Identifying concepts in the research question and their proper assignment to the PECO fields may have a decisive impact on the effectiveness of bibliographic database searches. This is due, among other things, to the fact that concepts related to individual PECO fields do not appear uniformly in article abstracts. Some analyses indicate that concepts related to the P and O fields appear much more often than those assigned to the I and C fields (in the case of the PICO formalism)---\cite{Hu2023}. This means that if we formulate a bibliographic query of the form 'P AND O', where P and O are concepts assigned to Population and Outcomes PECO fields, we can expect many responses from search engines. The opposite will occur if a query takes the form 'I AND C' with I and C representing concepts associated with Intervention and Comparison PECO fields. 

There is also a second reason for building the PECO (PICO) ontology as we did. When we have concepts in the research question associated with the PECO fields, we can attempt classifying retrieved abstracts (as 'relevant' or 'irrelevant' to the research question) based on the location of these concepts in the retrieved abstracts (\cite{Hu2023}). 

The most commonly used approach to classifying abstracts based on PICO (PECO) element occurrences uses a two--step procedure. The first step identifies the most significant sentences (concerning PICO element occurrences). If abstracts are structured (for example, divided into sections such as Methods, Results, etc.), then the choice of sections for further analysis is relatively simple; for example, results presented in \cite{Hu2023} show that the highest coverage of the PICO elements is in section Methods. If abstracts are not structured, then sentence classification models are created, such as that proposed in \cite{Hu2023} based on the Hierarchical Sequential Labeling Network approach. Recently, sentence classification models have been obtained by tuning the pre--trained language models for specific downstream tasks (\cite{Petroni2019}, \cite{Ding2021}, \cite{Liu2021}).

In the second step of approaches for abstract classifications based on PICO/PECO element occurrences, a deep neural network model is built. In recent works on the subject, LSTM--CRF within BERT models are used (\cite{Gu2022}); for example, in work reported in \cite{Hu2023}, PubMedBERT pre--trained model was used, and the NER model for the annotation was achieved, through fine tuning on the subset of the EBM--NLP corpus. 

The presence of EBM--NLP corpus, which utilized a crowdsourcing approach for the annotation process, revived the interest in abstract classification based on PICO/PECO elements occurrences and the use of NER annotators (\cite{Nguyen2017}, \cite{Dhra2021}). However, the use of NER--type models for the abstract classification requires the creation of training sets, the preparation of which is very laborious--- the use of the EBM--NLP set does not lead to very accurate NER models.

The PECO ontology presented in this paper can be used for abstract classification based on PICO/PECO element occurrences. The dictionary annotator could be created based on ontologies, providing an alternative to NER-type annotators. The clear advantage of the dictionary--based annotator is that it does not require a training set for its creation.

The paper presents PECO ontology, which can be used to support experts in formulating bibliographic database queries in the domain of food safety. The paper also describes how ontologies supporting queries to bibliographic databases can be created and eventually used in abstract annotations.

While building the PECO ontology, we decided to refer to the Data Collection Framework (\cite{EFSA2013}), a set of terminologies used by the European Food and Safety Authority (EFSA) to exchange information between organizations cooperating with EFSA. The set is in the form of files which contain specifications of these terminologies, including their codes, labels and relations with others. Since we want to use these terminologies in research question annotations, we transformed this set of terminologies into the new ontology, DCF--EFSA, in which terminologies become classes. Some classes of the new ontology were pinned into classes of the created PECO ontology. 

\subsection{PECO framework for research questions in food safety domain}

The scientific report \cite{EFSA2010} by EFSA enlists research questions suitable for systematic reviews in the food safety domain. They are divided into types such as an effect of a deliberate intervention, effect of exposure to a potential risk factor, assessment of a dose-dependent fate of a substance or dose-response relationship (toxicokinetics and toxicodynamics), environmental fate, prevalence of a disease or condition, occurrence of a substance. 
Considering the type of questions about the effects of an intervention or exposure, we will see that questions of this type are intended to assess the relationship between the factor and the population exposed to it. The key elements of questions about the effects of an intervention or exposure (acronyms PICO or PECO) are:
\begin{enumerate}
\item [$\bullet$] Population --- groups of people, groups of animals abused in the evaluation of the effects of a feed additive or the efficacy of a vaccine, plant species grown to assess unintended effects of pesticides on non-target organisms, a food or feed product taken into account in the assessment of the effects of a food processing process, a specific taxon used for environmental risk assessment
\item[$\bullet$] Intervention or Exposure --- the factor to which the population is exposed (an additive in food or feed, a vaccine, a chemical or pathogen in food or feed; introduced invasive species)
\item[$\bullet$] Comparator --- reference group in an experimental study, no study exposure to the factor of interest, different dose levels in assessing the effects of substances
\item[$\bullet$] Outcomes --- measurable properties of a population that indicate the consequences of an intervention or exposure.
\end{enumerate}

As an example of a properly defined research question, consider the following one (\cite{EFSA2010}): Does chemical X have a mutagenic effect on cells used in mutagenicity tests? In this question, all elements of the PECO formulation appear: Population = cells used in mutagenicity tests; Exposure = chemical X; Comparator = non-exposure
Outcome = mutagenicity. The considered question is a so-called closed-framed question (\cite{EFSA2010}) with all key elements and can be answered by conducting a systematic literature review. In contrast, the so-called open-framed question lacks some key elements, and the research study will likely fail to answer it. 
Another report \cite{EFSA2009} contains the risk assessment associated with epizootic hemorrhagic disease virus (EHDV). The analysis of the issue may lead to a number of research questions. One of them can be: In which species has EHDV been observed? This question is open-framed; it contains two PECO elements --- Outcome, which is EHDV and Population, which is not specified and must be determined by a literature search. Although the question is eligible, the bibliographic search can result in many articles that must be screened.

Table~\ref{tab:PECO-exaples} indicates the review research questions in different publications related to the food safety.
In~\cite{Wikoff_2017}, the Authors formulate a PECO question as follows: “For [population], is caffeine intake above [dose], compared to intakes [dose] or less, associated with adverse effects on [outcome]?”  In~\cite{Schreier_2022}, the authors add Study type to PECO, formulating the PECOS statement with studies as follows: any study type: in vivo, ex vivo, in vitro, in silico, mechanistic, and epidemiological (human). In~\cite{DeLuca_2021}, the authors included studies presenting exposure measures from indoor media, including consumer products, household articles, cleaning products, and personal care products, plus indoor air and dust, paired with PFAS concentrations in blood, serum or plasma from adults and/or children in the general population. Other examples of PECO research questions are given in~\cite{Morgan_2018}.
\begin{sidewaystable}
\caption{Examples of PECO-structured questions}
\label{tab:PECO-exaples}
\begin{tabular}{lp{2.2cm}p{3.8cm}p{4.2cm}p{3.4cm}}
\textbf{Refereces} &
  \cite{Cohen_2020}, \cite{Cimino_2017} &
  \cite{Wikoff_2017} &
  \cite{Schreier_2022} &
  \cite{DeLuca_2021} \\
  \hline
\textbf{Population} &
  Humans of all ages (including prenatal) &
  Four populations: healthy adults, healthy pregnant women, healthy adolescents (aged 12-19 years), and healthy children (aged 3-12 years). Only human studies were included (i.e., animal studies were excluded). &
  Humans, animals (whole organism), organisms, or models that use or target organs, tissues, cell lines, or cellular components. &
  Adults and/or children in the general population \\
\textbf{Exposure} &
  Neonic pesticides at any concentration &
  Caffeine intake (mg/day): for all outcomes except acute, the exposure values were 400 mg/day, 300 mg/day, and 2.5 mg/kg body weight/day for adults, pregnant women, and adolescents and children, respectively &
  Any type of measured or modelled exposure to PET oligomers (stressors) via the oral route or data supporting the estimation of oral exposure (incl. migration). Single oligomers and mixtures will be considered. &
  Measured occurrence of PFAS chemicals in indoor exposure media, including indoor air, dust, food packaging, articles (e.g. cooking utensils), materials (e.g. clothing), cleaning products, and personal care products. \\
\textbf{Comparator} &
  A comparison group exposed to lower levels (or no exposure or exposure below detection levels) compared to more highly exposed participants &
  For all outcomes except acute, Comparators were below or equal to 400 mg/day for adults, below 300 mg/day for pregnant women, and below 2.5 mg/kg body weight/day for adolescents and children &
  Humans, animals, organisms, organs, tissues, cell lines, or cellular components exposed to a lower level of PET oligomers than the more highly exposed subjects or treatment groups, vehicle-only treatment, or untreated control group. &
  A reference population exposed to lower levels, no exposure, or exposure below detection limits, such as the lower 10th percentile for PFAS serum concentrations from the U.S. general population from the National Health and Nutrition Exanimation Survey (NHANES). \\
\textbf{Outcome} &
  Any health effects &
  Acute toxicity, cardiovascular, bone and calcium, behaviour, and development and reproduction &
  Any effects or health outcomes, either a toxicological response or a response with the normal biological/ physiological range (incl. kinetic information), measured in the exposed human, animals (whole organism), organisms, organs, tissues, cell lines, or cellular components. &
  Serum (or whole blood, plasma) concentration of PFAS chemicals\\
\end{tabular}%
\end{sidewaystable}
\clearpage

Our proposition of PECO ontology extension is based on the above--mentioned framework. Thus, we utilized Population, Exposure, Comparator and Outcome classes. This framework describes one exposure event, its outcomes, and the population the exposure affected.
Adjusting these concepts and adapting PECO to the literature review use case needs the PECO framework to be extended with concepts describing and comparing information related to particular exposure effects in various studies on different population groups.
Thus, we added the concept of "Study", which allows us to describe and group, e.g. different 
toxicity studies (see Section S.1.8 in Supplementary Material) on various population
groups.

\begin{figure}[H]
    \centering
\includegraphics[width=\linewidth]{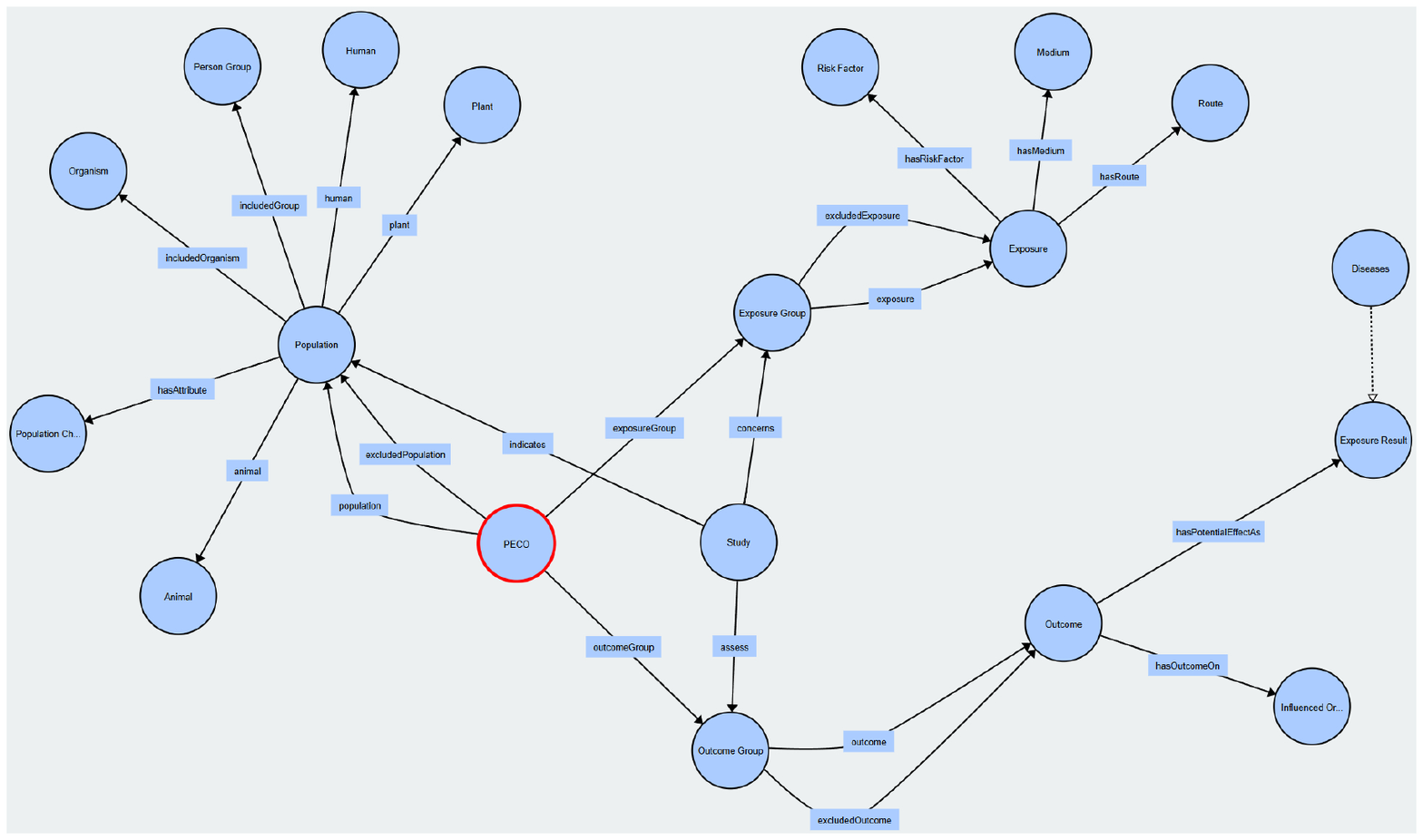}
    \caption{The main classes of the PECO extension.}
    \label{fig:onotology-full}
\end{figure}

Figure~\ref{fig:onotology-full} visualize the main classes of our PECO approach.

In the food safety domain, toxicity tests are often used on rats, other animals, or bacteria. Thus, we also added classes describing persons, population groups, and other organisms (see Figure S1 and Section S.1.5 in Supplementary Material). Noteworthy, all the notions and subclasses in our PECO ontology are related to the most pervasive medical ontologies used in food safety domain, i.e.: SNOMED CT \cite{snomed}; NCI Thesaurus \cite{nci}; ChEBI \cite{chebi}; FoodOn \cite{foodon}; MeSH \cite{mesh} and DCF--EFSA dictionaries.

The exposure concept needs to have defined such notions as: the route of the exposure (in food safety, the most often route is intake), the medium (the food product which contains the substance after consideration), and the risk factor that is the substance (or bacteria, etc.) under consideration -- see Section S.1.6 and Figure S2 in Supplementary Material. Also, the exposure can have many possible outcomes -- see Figure S3 and Section S.1.7 in Supplementary Material.

\subsection{Identifying PECO terms in questions}

This paper proposes an approach for identifying PECO terms in a phrase initializing a systematic literature review. The approach uses the PECO ontology presented in the previous sections and machine learning techniques for analyzing relations between concepts of ontologies being parts of the PECO ontology. We denote by $ont_0$ the PECO ontology and by $ont_i$, $i=1,\ldots,m$, the $i$th ontology supporting the PECO ontology.

To apply the approach procedure, the following steps must be performed first.
\begin{description}
    \item[1. ] The PECO ontology in the {\it owl} format is created, ontologies $ont_i$, $i=1,\ldots,m$ are available in {\it owl} format. Suppose that $PECO(ont_i)$, $i=1,\ldots,m$, are concepts of ontology $ont_i,$ which are also concepts of the PECO ontology. 
    \item[2. ] For each ontology $ont_i$, $i=0,\ldots,m$ use their {\it owl} representations to create the graphs containing all relations between their concepts---$Graph_i$, $i=0,\ldots,m$. 
    \item[3. ] For each $Graph_i$, $i=0,\ldots,m$ evaluate the table $Parents_i$ listing for each concept from $ont_i$ their paraents.
    \item [4. ] Create dictionaries $Dict_i$, $i=0,\ldots,m$ for all ontologies $ont_i$, $i=0,\ldots,m$ and integrate them with the chosen annotator.
\end{description}

The described procedure requires using several tools for ontology management. For example, to create $Graph_i$, $i=0,\ldots,m$, one can use one of the function ROBOT environment (\cite{ROBOT}) (here in the case of \verb|SNOMED| ontology--the resulting ontology is \verb|snomed_reasoned|)
\begin{verbatim}
robot reason --reasoner ELK 
--input ..\Ontologie\SNOMED.owl 
--output ..\Ontologie\snomed_reasoned.owl
\end{verbatim}

ROBOT environment can also be used to evaluate tables $Parents_i$, $i=0,\ldots,m$ and tables which enable fully described the paths generated by the procedure, in particular by adding to the specifications synonymous of concepts creating the paths.

The process of identifying PECO terms is realized by {\it Algorithm}. Lines 1--2 of the pseudocode initialize sets of concepts associated with the categories P, E, C and O of the PECO formalism: $concepts_P$, $concepts_E$, $concepts_C$, $concepts_O$. Lines 3--8 are responsible for the question (initializing the SLR process) annotation generating sets of concepts identified in the question---$Concepts_i$, $i=1,\ldots,m$, where we assume that concepts from $m$ ontologies are pinned into the concepts of the PECO ontology. The loop of lines 9--34 realizes the process of filling in sets: $concepts_P$, $concepts_E$, $concepts_C$, $concepts_O$. It is accomplished by generating paths $path_i(concept)$ from each $concept\in Concepts_i$ into the root of the ontology tree (lines 10--12). The paths are evaluated with the help of the tables $Parents_i$. Then, each generated path within the ontology $ont_i$ is analyzed to see if it contains elements ($item$) that are located in the PECO ontology---$item\in PECO(ont_i)$ (lines 13--14). If this situation occurs, it means that the $item$ is a PECO ontology concept---$item\in ont_0$. Therefore, we can construct paths $path_0(item)$, with the help of the table $Parents_0$, that lead from the concept $item$ to the root of the tree of ontology $ont_0$ (lines 15--16).

The pseudocode lines 17-30 are used to assign $concept$ identified in $question$ to one of the four categories P, E, C, or O of the PECO classification. The PECO ontology is built so that $path_0(item)$ will contain one of the concepts: $Population$, $Exposure$, $Comparator$, and $Outcome$, which we identify with these categories.
\begin{algorithm}
\caption*{{\bf Algorithm} (PECO terms identification)}
\begin{algorithmic}[1]
\STATE set $concepts_P = \emptyset$, $concepts_E = \emptyset$
\STATE set $concepts_C = \emptyset$, $concepts_O = \emptyset$
\FOR{$i=1$ to $m$}
\STATE annotate {\it question} with the dictionary
\STATE annotator with the dictionary $Dict_i$ 
\STATE getting the set of concepts---$Concepts_i$ being
\STATE the subset of concepts of $ont_i$
\ENDFOR
\FOR{$i=1$ to $m$}
\FOR{$concept\in Concepts_i$}
\STATE using $Parents_i$ evaluate path---$path_i(concept)$ 
\STATE from $concept$ to the root of the tree of ontology $ont_i$
\FOR{$item\in path_i(concept)$}
\IF{$item \in PECO(ont_i)$}
\STATE using $Parents_0$ evaluate path---$path_0(item)$
\STATE from $item$ to the root of $ont_0$
\FOR{$elem\in path_0(item)$}
\IF{$elem = Population$}
\STATE update $concepts_P$ by adding to it $concept$
\ENDIF
\IF{$elem = Exposure$}
\STATE update $concepts_E$ by adding to it $concept$
\ENDIF
\IF{$elem = Comparator$}
\STATE update $concepts_C$ by adding to it $concept$
\ENDIF
\IF{$elem = Outcome$}
\STATE update $concepts_O$ by adding to it $concept$
\ENDIF
\ENDFOR
\ENDIF
\ENDFOR
\ENDFOR
\ENDFOR
\end{algorithmic}
\end{algorithm}

The essential element of our procedure is annotating the $question$ text that triggers the SLR process. We analyzed the properties of several available annotators to choose a suitable annotator. They were compared not only concerning their accuracy but also by taking into account their computational time efficiency. The following annotators were considered: the NCBO annotator based on the m-grep algorithm (the annotator used in NCBO portal \cite{bib22}), the NOBLE annotator developed at Pennsylvania University \cite{bib23}, the cTAKEs annotator developed for the Mayo clinics \cite{bib24}, and the Neji annotator \cite{bib25}, an open source framework optimized for biomedical concept recognition which provides both dictionary and machine learning--based approaches. The review paper \cite{bib26} revealed that the NOBLE annotator is a strong candidate for inclusion in our application. This is because it provides the best accuracy among considered annotators, and its time efficiency is acceptable.

\section{Results}
We tested our ontology against several systematic literature review questions. Three of them are discussed in the paper, in addition, two of them are presented in the Supplementary Material in the same way as these three. The remaining 25 are available at the website https://dx.doi.org/10.5281/zenodo.14989098 where the Python scripts realizing {\it Algorithm} are also included. These scripts were used to generate all paths from the node of an ontology tree representing the concept identified by the annotator in the analyzed question to the root of the PECO ontology. These paths are also available there, the paper and Supplementary Material provides the discussion of these paths with respect to 5 chosen questions. 

\noindent {\it Question 1.} {\bf Does chemical Polybrominated biphenyls have a genotoxic effect or cancer induction in rat liver?}

\begin{figure}[H]
    \centering
    \includegraphics[width=0.6\linewidth]{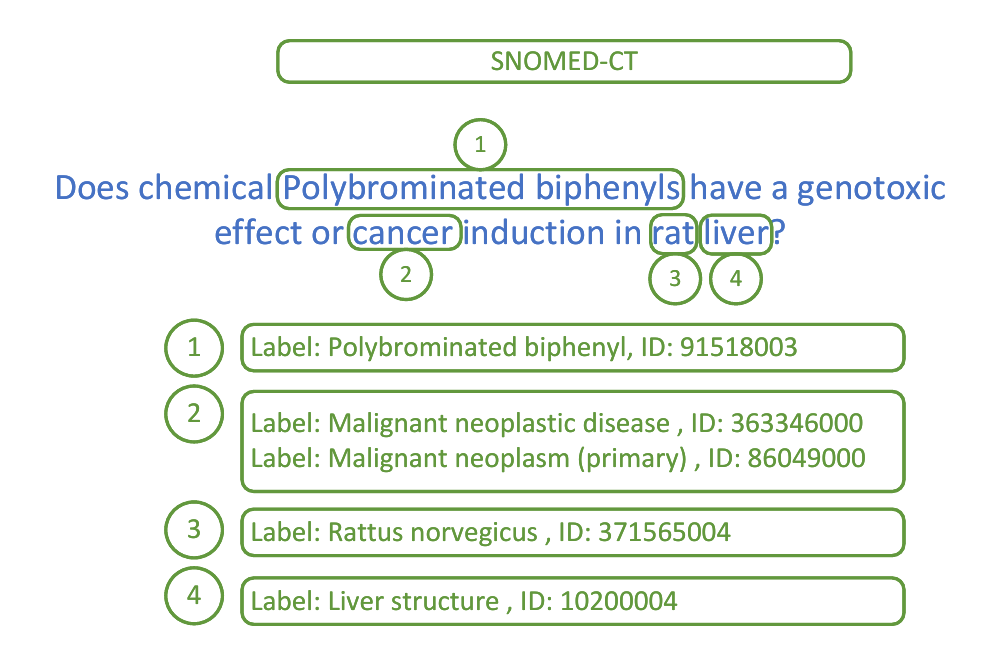}
    \caption{Demonstration of question annotation using the SNOMED-CT ontology}
    \label{fig:question_snomed}
\end{figure}

This question was annotated by the NOBLE dictionary annotator, with dictionaries built around the ontologies: SNOMED CT; NCI Thesaurus; ChEBI; FoodOn; MeSH and DCF--EFSA. The results of the annotation are in the form of JSON files which are also presented at the website. The example of the annotation based on  the SNOMED CT ontology is presented in Figure ~\ref{fig:question_snomed}.

In the case of SNOMED CT {\it Algorithm} identified 60 different paths from the concepts found by the annotator to the root of the tree of the PECO ontology. The number follows from the fact that there are several paths in the tree of SNOMED CT ontology from the concepts found to SNOMED CT concepts which are included in the PECO ontology. There are also different paths from these concepts to the root of the PECO ontology tree.
\begin{figure}[H]
    \centering
    \includegraphics[width=\linewidth]{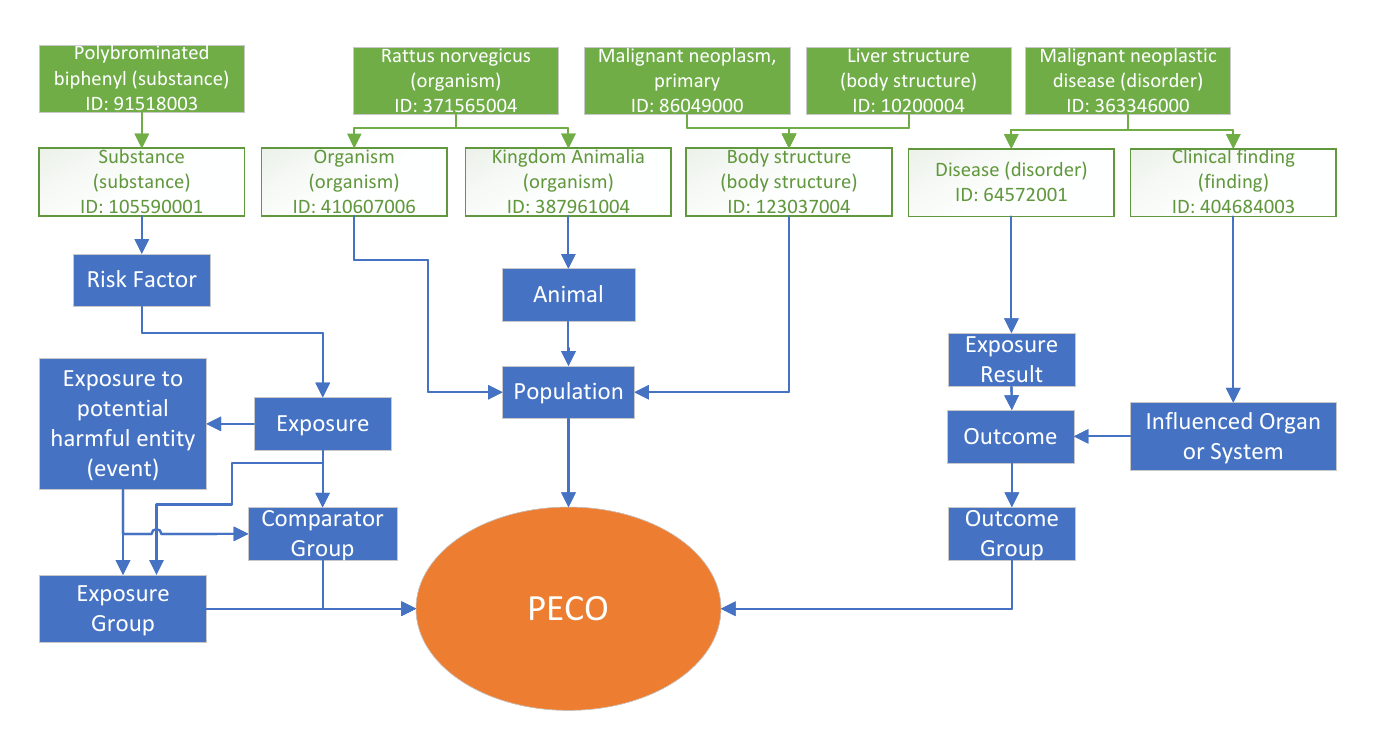}
    \caption{Paths in the PECO ontology for the concepts identified in the question}
    \label{fig:snomed_paths}
\end{figure}

However, if we take into account only parts of paths which indicate the concepts identified in the question, concepts that mediate between the ontology under consideration and the PECO ontology and concepts of the PECO ontology to which we want to make the assignment, we will get the following paths (see Figure \ref{fig:snomed_paths}):
\begin{Verbatim}[commandchars=\\\{\}, codes={\catcode`$=3\catcode`^=7}]
\textcolor{Green}{91518003,Polybrominated biphenyl (substance) $\to$ } 
\textcolor{Green!60}{105590001,Substance (substance) } \textcolor{Blue}{$\to$ Exposure}
\textcolor{Green}{371565004,Rattus norvegicus (organism) $\to$ } 
\textcolor{Green!60}{387961004,Kingdom Animalia (organism) } \textcolor{Blue}{$\to$ Population}
\textcolor{Green}{363346000,Malignant neoplastic disease (disorder) $\to$ } 
\textcolor{Green!60}{64572001,Disease (disorder)} \textcolor{Blue}{$\to$ Outcome}
\textcolor{Green}{86049000,Malignant neoplasm, primary } \textcolor{Green}{(morphologic abnormality) $\to$ }
\textcolor{Green!60}{123037004,Body structure } \textcolor{Green!60}{(body structure)} \textcolor{Blue}{$\to$ Population}
\textcolor{Green}{371565004,Rattus norvegicus (organism) $\to$ } 
\textcolor{Green!60}{410607006,Organism (organism),Organism}  \textcolor{Blue}{$\to$ Population}
\textcolor{Green}{10200004,Liver structure (body structure) $\to$ }
\textcolor{Green!60}{23037004,Body structure (body structure) } \textcolor{Blue}{$\to$ Population}
\textcolor{Green}{363346000,Malignant neoplastic disease (disorder) $\to$ }
\textcolor{Green!60}{404684003,Clinical finding (finding) } \textcolor{Blue}{$\to$ Outcome}
\end{Verbatim}




As an example of the full path, consider assignment: 363346000--Outcome 
\begin{Verbatim}[commandchars=\\\{\}, codes={\catcode`$=3\catcode`^=7}]
['363346000', 'Malignant neoplastic disease (disorder)', 
'CA - Cancer', 'Cancer', 'Malignant neoplasm', 'Malignant tumor'], 
['55342001', 'Neoplastic disease (disorder)', 
'NG - Neoplastic growth', 'NG - New growth', 'Neoplasia', 
'Neoplasm', 'Neoplastic growth', 'New growth'], ['399981008', 
'Neoplasm and/or hamartoma (disorder)'], ['64572001', 
'Disease (disorder)', 'Clinical disease AND/OR syndrome', 
'Clinical disease AND/OR syndrome present', 'Disease AND/OR 
syndrome present', 'Diseases', 'Disorder', 'Disorders', 
'Syndrome', 'Disease'], ['ExposureResult','Exposure Result'],
['Outcome','Outcome'], ['OutcomeGroup', 'Outcome Group'], ['PECO', 
'PECO']
\end{Verbatim}

The listing shows the full description of the path from the identified concept to the root of PECO ontology. The first element in the bracket is the concept ID, the next one is the concept label and the remaining elements of the list (if they exist) are the concept synonyms, which can be used in the process of reformulating questions to bibliographic databases.


In the case of NCI Thesaurus {\it Algorithm} identified 7 different paths from the concepts, found by the annotator, to the root of the tree of the PECO ontology, and if we consider only their shortened versions, we obtain:
\begin{Verbatim}[commandchars=\\\{\}, codes={\catcode`$=3\catcode`^=7}]
\textcolor{Green}{C44436,Polybrominated Biphenyl $\to$} \textcolor{Green!60}{C1908,Drug, } 
\textcolor{Green!60}{Food, Chemical or Biomedical Material} \textcolor{Blue}{$\to$ Exposure }
\textcolor{Green}{C60581,Rat Liver $\to$ C22188,Experimental Organism }\textcolor{Green!60}{Anatomical Concept} 
\textcolor{Blue}{$\to$ Population}
\textcolor{Green}{C22494,Chemical-Induced Change $\to$} \textcolor{Green!60}{C22494,Chemical $\to$ } \textcolor{Green!60}{Induced Change} 
\textcolor{Blue}{$\to$ Study}
\textcolor{Green}{C18078,Carcinogenesis $\to$}  \textcolor{Green!60}{C17828,Biological Process }\textcolor{Blue}{$\to$ Outcome}
\end{Verbatim}
 

{\it Algorithm} identified 18 different paths in the case of MeSH ontology and their shortened versions are as follows:
\begin{Verbatim}[commandchars=\\\{\}, codes={\catcode`$=3\catcode`^=7}]
\textcolor{Green}{D02.455.426.559.389.185.680,Polybrominated Biphenyls $\to$ }
\textcolor{Green!60}{D02,Organic Chemicals} \textcolor{Blue}{$\to$ Exposure }
\textcolor{Green}{D011075,Polybrominated Biphenyls $\to$}  \textcolor{Green!60}{D02,Organic} \textcolor{Green}{Chemicals} \textcolor{Blue}{$\to$ Exposure }
\textcolor{Green}{D02.455.526.368.700,Polybrominated Biphenyls $\to$ } \textcolor{Green!60}{D02,Organic Chemicals} 
\textcolor{Blue}{$\to$ Exposure }
\textcolor{Green}{D011075,Polybrominated Biphenyls} - \textcolor{Green!60}{D02,Organic }\textcolor{Green!60}{Chemicals} \textcolor{Blue}{$\to$ Exposure }
\textcolor{Green}{D008099,Liver $\to$ } \textcolor{Green!60}{A03,Digestive System} \textcolor{Blue}{$\to$ Population }
\textcolor{Green}{A03.620,Liver $\to$} \textcolor{Green!60}{A03,Digestive System} \textcolor{Blue}{$\to$ Population }
\end{Verbatim}


{\it Algorithm} identified 285 different paths on the basis of the ChEBI dictionary. The result is represented by the following shortened path:
\begin{Verbatim}[commandchars=\\\{\}, codes={\catcode`$=3\catcode`^=7}]
\textcolor{Green}{CHEBI:134049,polybromobiphenyl -} \textcolor{Green!60}{CHEBI:24431,chemical } \textcolor{Green!60}{entity} 
\textcolor{Blue}{$\to$ Exposure }
\end{Verbatim}


{\it Algorithm} identified 329 different paths from the concepts found by the annotator, with the FoodOn dictionary, which resulted in the following assignments:
\begin{Verbatim}[commandchars=\\\{\}, codes={\catcode`$=3\catcode`^=7}]
\textcolor{Green}{CHEBI:17097,biphenyl $\to$} \textcolor{Green!60}{CHEBI:24431,chemical entity}  \textcolor{Blue}{$\to$ Exposure }
\textcolor{Green}{FOODON:03309772,liver (whole) $\to$} \textcolor{Green!60}{FOODON:00002403,food } \textcolor{Green!60}{material} 
\textcolor{Blue}{$\to$ Exposure }
\textcolor{Green}{CHEBI:22888,biphenyls $\to$} \textcolor{Green!60}{CHEBI:24431,chemical entity } \textcolor{Blue}{$\to$ Exposure }
\end{Verbatim}

No concept of DCF--EFSA was identified in the first question.

\noindent {\it Question 2.} {\bf For a patient at high risk of cardiovascular events and who is concerned about erectile dysfunction, can you prescribe ACEb-inhibitors, angiotensin receptor blockers, or calcium channel blockers without worrying about his sexual functioning? }

For SNOMED CT, the assignments are as follows:
\begin{Verbatim}[commandchars=\\\{\}, codes={\catcode`$=3\catcode`^=7}]
\textcolor{Green}{76859005,Sexual function (observable entity) $\to$} 
\textcolor{Green!60}{363787002,Observable entity (observable entity)}\textcolor{Blue}{$\to$ Population}
\textcolor{Green}{79015004,Worried (finding) $\to$} \textcolor{Green!60}{404684003,Clinical finding } \textcolor{Green!60}{(finding)} 
\textcolor{Blue}{$\to$ Outcome}
\textcolor{Green}{45648004,Angiotensin receptor (substance) $\to$}
\textcolor{Green!60}{105590001,Substance (substance)} \textcolor{Blue}{$\to$ Exposure}
\textcolor{Green}{45648004,Angiotensin receptor (substance) $\to$} 
\textcolor{Green!60}{115668003,Biological substance (substance)} \textcolor{Blue}{$\to$ Population}
\textcolor{Green}{860914002,Erectile dysfunction (disorder) $\to$} 
\textcolor{Green!60}{404684003,Clinical finding (finding)} 
\textcolor{Blue}{$\to$ Outcome}
\textcolor{Green}{373304005,Substance with calcium channel blocker} 
\textcolor{Green}{mechanism of action (substance) } \textcolor{Green!60}{$\to$ 105590001,} \textcolor{Green!60}{Substance (substance)} 
\textcolor{Blue}{$\to$ Exposure}
\textcolor{Green}{395112001,Cardiovascular event risk (finding) $\to$ } 
\textcolor{Green!60}{373304005,Substance with calcium channel blocker }\textcolor{Green!60}{mechanism of action} 
\textcolor{Green!60}{(substance) $\to$ 105590001,Substance (substance)} \textcolor{Blue}{$\to$ Exposure}
\end{Verbatim}

In the case of the MeSH ontology the shortened paths are as follows:
\begin{Verbatim}[commandchars=\\\{\}, codes={\catcode`$=3\catcode`^=7}] 
\textcolor{Green}{D27.505.519.562.249,Calcium Channel Blockers $\to$ } 
\textcolor{Green!60}{D27,Chemical Actions and Uses} \textcolor{Blue}{$\to$ Exposure}
\textcolor{Green}{D002121,Calcium Channel Blockers $\to$ } \textcolor{Green!60}{D27,Chemical Actions and Uses} 
\textcolor{Blue}{$\to$ Exposure}
\textcolor{Green}{E05.318.740.600.800,Risk $\to$} \textcolor{Green!60}{E05,Investigative } \textcolor{Green!60}{Techniques} \textcolor{Blue}{$\to$ Study}
\textcolor{Green}{D007172,Erectile Dysfunction $\to$} \textcolor{Green!60}{C12,Male } \textcolor{Green!60}{Urogenital Diseases} 
\textcolor{Blue}{$\to$ Outcome}
\end{Verbatim}

For NCI Thesaurus the following shortened paths were found:
\begin{Verbatim}[commandchars=\\\{\}, codes={\catcode`$=3\catcode`^=7}]
\textcolor{Green}{C29597,Histidine $\to$} \textcolor{Green!60}{C1908,Drug, Food,} \textcolor{Green!60}{Chemical or Biomedical} 
\textcolor{Green!60}{Material} \textcolor{Blue}{$\to$ Exposure}
\textcolor{Green}{C333,Calcium Channel Blocker $\to$} \textcolor{Green!60}{C1908, Drug,} \textcolor{Green!60}{Food, Chemical or}
\textcolor{Green!60}{Biomedical Material} \textcolor{Blue}{$\to$ Exposure}
\textcolor{Green}{C122458,High Risk Acute Leukemia $\to$} \textcolor{Green!60}{C7057, Disease,}
\textcolor{Green!60}{Disorder or Finding} \textcolor{Blue}{$\to$ Outcome}
\textcolor{Green}{C66930,Angiotensin II Receptor Antagonist $\to$} 
\textcolor{Green!60}{C1908, Drug, Food, Chemical or Biomedical Material} \textcolor{Blue}{$\to$ Exposure}
\textcolor{Green}{C12686,Cardiovascular System $\to$} \textcolor{Green!60}{C12219, Anatomic } 
\textcolor{Green!60}{Structure, System, or Substance} \textcolor{Blue}{$\to$ Population}
\textcolor{Green}{C100039,American College of Cardiology/American }
\textcolor{Green}{Heart Association Lesion Complexity Score C $\to$} 
\textcolor{Green!60}{C7057,} \textcolor{Green!60}{Disease, Disorder or Finding} \textcolor{Blue}{$\to$ Outcome}
\textcolor{Green}{C118256,Sexual Function $\to$} \textcolor{Green!60}{C17828,Biological Process} \textcolor{Blue}{$\to$ Exposure}
\textcolor{Green}{C34801,Male Erectile Disorder $\to$} \textcolor{Green!60}{C7057,Disease,} \textcolor{Green!60}{Disorder or Finding} 
\textcolor{Blue}{$\to$ Outcome}
\textcolor{Green}{C55615,Erectile Dysfunction, CTCAE $\to$} \textcolor{Green!60}{C7057,Disease,} 
\textcolor{Green!60}{Disorder or Finding} \textcolor{Blue}{$\to$ Outcome}
\textcolor{Green}{C3133,Impotence $\to$} \textcolor{Green!60}{C7057,Disease, Disorder} \textcolor{Green!60}{or Finding} \textcolor{Blue}{$\to$ Outcome}
\end{Verbatim}

For the ChEBI ontology the following assignments were evaluated:
\begin{Verbatim}[commandchars=\\\{\}, codes={\catcode`$=3\catcode`^=7}] 
\textcolor{Green}{CHEBI:29320,calcium(0) $\to$} \textcolor{Green!60}{CHEBI:24431,chemical entity} \textcolor{Blue}{$\to$ Exposure}
\textcolor{Green}{CHEBI:2719,Ile(5)-angiotensin II $\to$} \textcolor{Green!60}{CHEBI:24431,} \textcolor{Green!60}{chemical entity} 
\textcolor{Blue}{$\to$ Exposure}
\textcolor{Green}{CHEBI:35222,inhibitor $\to$} \textcolor{Green}{CHEBI:50906,role} \textcolor{Blue}{$\to$ Exposure}
\textcolor{Green}{CHEBI:48433,angiotensin $\to$} \textcolor{Green!60}{CHEBI:24431,chemical } \textcolor{Green!60}{entity} \textcolor{Blue}{$\to$ Exposure}
\textcolor{Green}{CHEBI:15971,L-histidine $\to$} \textcolor{Green!60}{CHEBI:24431,chemical } \textcolor{Green!60}{entity} \textcolor{Blue}{$\to$ Exposure}
\textcolor{Green}{CHEBI:29979,L-histidine residue $\to$} \textcolor{Green!60}{CHEBI:24431,} \textcolor{Green!60}{chemical entity} 
\textcolor{Blue}{$\to$ Exposure}
\textcolor{Green}{CHEBI:38215,calcium channel blocker $\to$} \textcolor{Green!60}{CHEBI:50906,role} \textcolor{Blue}{$\to$ Exposure}
\end{Verbatim}

For the FoodOn onlogy the shortened paths are:
\begin{Verbatim}[commandchars=\\\{\}, codes={\catcode`$=3\catcode`^=7}]
\textcolor{Green}{CHEBI:22984,calcium atom $\to$} \textcolor{Green!60}{CHEBI:24431,chemical} \textcolor{Green!60}{entity} \textcolor{Blue}{$\to$ Exposure}
\end{Verbatim}

For DCF--EFSA the assignments are as follows:

\begin{Verbatim}[commandchars=\\\{\}, codes={\catcode`$=3\catcode`^=7}]
\textcolor{Green}{A0EXH,Calcium $\to$} \textcolor{Green!60}{MTXingred,Ingredient} \textcolor{Blue}{$\to$ Exposure}
\textcolor{Green}{A0EXH,Calcium -} \textcolor{Green!60}{MTXreport,Reporting hierarchy} \textcolor{Blue}{$\to$ Exposure}
\textcolor{Green}{A0EXH,Calcium -} \textcolor{Green!60}{MTXfort,Fortification-agent} \textcolor{Blue}{$\to$ Exposure}
\textcolor{Green}{A0EXH,Calcium -} \textcolor{Green!60}{MTX,MTX} \textcolor{Blue}{$\to$ Exposure}
\end{Verbatim}

\noindent {\it Question 3.} {\bf Human exposure to PET oligomers migrated into food and beverages through food contact materials (FCMs).}

For the SNOMED CT ontology the assignments are as follows:
\begin{Verbatim}[commandchars=\\\{\}, codes={\catcode`$=3\catcode`^=7}]
\textcolor{Green}{79139007,Petting (finding) $\to$} \textcolor{Green!60}{404684003,Clinical } \textcolor{Green!60}{finding (finding)} 
\textcolor{Blue}{$\to$ Outcome}
\textcolor{Green}{337915000,Homo sapiens (organism) $\to$} \textcolor{Green!60}{387961004,} \textcolor{Green!60}{Kingdom Animalia}
\textcolor{Green!60}{(organism)} \textcolor{Blue}{$\to$ Population}
\textcolor{Green}{337915000,Homo sapiens (organism) $\to$} \textcolor{Green!60}{410607006,Organism } \textcolor{Green!60}{(organism)} 
\textcolor{Blue}{$\to$ Population}
\end{Verbatim}

In the case of the MeSH ontology the shortened paths are:
\begin{Verbatim}[commandchars=\\\{\}, codes={\catcode`$=3\catcode`^=7}] 
\textcolor{Green}{D019602,Food and Beverages -} \textcolor{Green!60}{J02,Food and } \textcolor{Green!60}{Beverages} \textcolor{Blue}{$\to$ Exposure}
\textcolor{Green}{J02,Food and Beverages -} \textcolor{Green!60}{J02,Food and} \textcolor{Green!60}{Beverages} \textcolor{Blue}{$\to$ Exposure}
\end{Verbatim}

For the ChEBI ontology the following assignments were evaluated:

\begin{Verbatim}[commandchars=\\\{\}, codes={\catcode`$=3\catcode`^=7}]
\textcolor{Green}{CHEBI:131701,poly(ethylene terephthalate)(1-) $\to$} 
\textcolor{Green!60}{CHEBI:24431,chemical entity} \textcolor{Blue}{$\to$ Exposure}
\textcolor{Green}{CHEBI:132554,oligomer $\to$} \textcolor{Green!60}{CHEBI:24431,chemical} \textcolor{Green!60}{entity} \textcolor{Blue}{$\to$ Exposure}
\textcolor{Green}{CHEBI:33290,food $\to$} \textcolor{Green!60}{CHEBI:50906,role} 
\textcolor{Blue}{$\to$ Exposure}
\textcolor{Green}{CHEBI:28915,fosfomycin $\to$} \textcolor{Green!60}{CHEBI:24431,chemical} \textcolor{Green!60}{entity} \textcolor{Blue}{$\to$ Exposure}
\end{Verbatim}

For NCI Thesaurus the assignments are as follows:
\begin{Verbatim}[commandchars=\\\{\}, codes={\catcode`$=3\catcode`^=7}]
\textcolor{Green}{C1949,Food or Food Product $\to$} 
\textcolor{Green!60}{C1908,} \textcolor{Green!60}{Drug, Food, Chemical or Biomedical Material} \textcolor{Blue}{$\to$ Exposure}
\textcolor{Green}{C91084,Ferric Carboxymaltose Solution $\to$} 
\textcolor{Green!60}{C1908,Drug,} \textcolor{Green!60}{Food, Chemical or Biomedical Material} \textcolor{Blue}{$\to$ Exposure}
\textcolor{Green}{C62695,Food $\to$} \textcolor{Green!60}{C1908,Drug, Food, Chemical or } \textcolor{Green!60}{Biomedical Material} 
\textcolor{Blue}{$\to$ Exposure}
\textcolor{Green}{C85058,Beverage $\to$} \textcolor{Green!60}{C1908,Drug, Food, Chemical or } \textcolor{Green!60}{Biomedical Material} 
\textcolor{Blue}{$\to$ Exposure}
\textcolor{Green}{C47954,Communication Contact $\to$} \textcolor{Green!60}{C17005,Population Group} \textcolor{Blue}{$\to$ Population}
\textcolor{Green}{C91084,Ferric Carboxymaltose Solution $\to$} 
\textcolor{Green!60}{C1908,Drug, } \textcolor{Green!60}{Food, Chemical or Biomedical Material} \textcolor{Blue}{$\to$ Exposure}
\textcolor{Green}{C91084,Ferric Carboxymaltose Solution $\to$} 
\textcolor{Green!60}{C1908,Drug,} \textcolor{Green!60}{Food, Chemical or Biomedical Material} \textcolor{Blue}{$\to$ Exposure}
\textcolor{Green}{C17941,Exposure $\to$} \textcolor{Green!60}{C17941,Exposure} \textcolor{Blue}{$\to$ Exposure}
\end{Verbatim}

For DCF--EFSA the following relations were identified:
\begin{Verbatim}[commandchars=\\\{\}, codes={\catcode`$=3\catcode`^=7}]
\textcolor{Green}{A0C5Z,Food contact materials $\to$} \textcolor{Green!60}{MTXreport,Reporting } \textcolor{Green!60}{hierarchy} 
\textcolor{Blue}{$\to$ Exposure}
\textcolor{Green}{A0C5Z,Food contact materials $\to$} \textcolor{Green!60}{MTX,MTX}\textcolor{Blue}{$\to$ Exposure}
\end{Verbatim}

No one concept of Foodon and MeSH ontology was found.

The paper presents the results of applying the implementation of {\it Algorithm} to 5 questions (the results for two are given in Section S2 of Supplementary Material). The results show that the use of 6 ontologies connected to our PECO ontology allows us to assign PECO formalism categories to the terms identified by the annotator in an appropriate way. The results also confirm that the selection of concepts from the considered ontologies for use in the PECO ontology was correct.


\section{Discussion}
The paper presents an ontology that can be used to create queries to bibliographic databases in accordance with the PECO formalism. The paper also proposes a methodology for its application, along with the tools that can be used to implement the methodology. In the first step of the procedure, important question's terms are identified using a dictionary annotator based on an ontology from the question domain. Then, the terms (concepts of the  ontology), together with all concepts lying on paths from these terms to the root of the ontology, can be used in queries to bibliographic databases to collect articles related to the question. 

The proposed ontology and tools related to it were used to identify PECO elements in 30 research questions from  food safety domain (presented in this paper, its supplementary material and on the website https://dx.doi.org/10.5281/zenodo.14989098). The tests performed indicate that the proposed methodology can be helpful in formulating questions for bibliographic databases in accordance with the PECO formalism. The effectiveness of the approach can be increased by using additional ontologies, for example those that would better reflect the knowledge related to food production.


Since the introduction of the PICO formalism in 1995 (\cite{R1995}), in order to well formulate research questions that facilitate literature searches in the field of evidence-based medicine (EBM), a number of automated approaches to PICO element extraction have been developed. 
Previous works have relied on rule--based and machine learning (ML) approaches and have been heavily dependent on hand--crafted features (\cite{Huang2006}, \cite{chabou2018}). Recently, deep learning (DL)-based approaches have been used to overcome the tedious task of feature engineering and increase efficiency (\cite{Jin2018}, \cite{Zhang2020}). 
Both ML and DL approaches require access to an annotated corpus to achieve high accuracy. Unfortunately, a large and publicly available corpus of annotated abstracts for PICO extraction is not currently available, as its creation requires the time and expense of experts manual annotation of PICO elements in a large number of abstracts. The ontology and tools presented in the paper can be used to automatically extract PECO elements, in partcular from abstracts of randomized controlled trials in order to perform evidence synthesis (\cite{Hu2023}). Furthermore, the ontology and the tools can be used to create corpora composed of annotated abstracts utilized then in training NER models (\cite{Hu2023}).

\section{Acknowledgements}
The work has been supported by funds from Norway grants under the
contract NOR/POLNOR/REFSA/0059/2019-00. 




\section{Additional information}

The data and codes underlying this article are available at https://dx.doi.org/10.5281/zenodo.14989098

\bibliographystyle{sn-nature}
\bibliography{bibliography}

\newpage

\appendix
\renewcommand{\thesection}{S}
\renewcommand{\thesection}{S.\arabic{section}}

\renewcommand{\thefigure}{S\arabic{figure}}
\setcounter{figure}{0}
\renewcommand{\thetable}{S\arabic{table}}
\setcounter{table}{0}

\section{Supplementary Material\label{app}}
Supplementary Material consists of three parts:
\begin{enumerate}
\item[1.] detailed descriptions of the main subtrees of the PECO ontology with the enumeration of classes included in the PECO ontology and taken from SNOMED CT, MeSH, ChEBI, NCI Thesaurus, FoodON and DCF--EFSA ontologies
\item[2.] assignments of ontology classes, identified by the annotator in two research questions, to the PECO categories
\item[3.] figures showing the structure of the PECO ontology.
\end{enumerate}

\subsection{Subtrees of PECO ontology\label{app:peco}}

\begin{enumerate}[topsep=0.5pt, partopsep=0.5pt, itemsep=0.5pt, parsep=0.5pt,before=\color{RoyalBlue},label=\protect\circled{blue!80}]
\footnotesize
\item \textbf{PECO}
\begin{enumerate}[topsep=0.5pt, partopsep=0.5pt, itemsep=0.5pt, parsep=0.5pt, label=\protect\circled{blue!40}]
    \item \textbf{Comparator Group} \\ \textit{(PECO)}
    \item \textbf{Exposure Group} \\ \textit{(PECO)}
    \item \textbf{Outcome Group} \\ \textit{(PECO)}
    \item \textbf{Population} \\ \textit{(PECO)}
\end{enumerate}
\end{enumerate}

\subsection{Comparator group subtree \label{app:compgr}}

\begin{enumerate}[topsep=0.5pt, partopsep=0.5pt, itemsep=0.5pt, parsep=0.5pt,before=\color{RoyalBlue},label=\protect\circled{blue!80}]
\footnotesize
\item \textbf{Comparator Group}
\begin{enumerate}[topsep=0.5pt, partopsep=0.5pt, itemsep=0.5pt, parsep=0.5pt, label=\protect\circled{blue!40}]
    \item \textbf{Exposure} \\ \textit{(NCI Thesaurus, ID: C17941)}
    \item \textbf{Exposure to potentially harmful entity (event)} \\ \textit{(SNOMED CT, ID: 418715001)}
\end{enumerate}
\end{enumerate}

\subsection{Exposure group subtree \label{app:expgr}}

\begin{enumerate}[topsep=0.5pt, partopsep=0.5pt, itemsep=0.5pt, parsep=0.5pt,before=\color{RoyalBlue},label=\protect\circled{blue!80}]
\footnotesize
\item \textbf{Exposure Group}
\begin{enumerate}[topsep=0.5pt, partopsep=0.5pt, itemsep=0.5pt, parsep=0.5pt, label=\protect\circled{blue!40}]
    \item \textbf{Exposure} \\ \textit{(NCI Thesaurus, ID: C17941)}
    \item \textbf{Exposure} \\ \textit{(PECO)}
    \item \textbf{Exposure to potentially harmful entity (event)} \\ \textit{(SNOMED CT, ID: 418715001)}
\end{enumerate}
\end{enumerate}

\subsection{Outcome group subtree \label{app:outgr}}

\begin{enumerate}[topsep=0.5pt, partopsep=0.5pt, itemsep=0.5pt, parsep=0.5pt,before=\color{RoyalBlue},label=\protect\circled{blue!80}]
\footnotesize
\item \textbf{Outcome Group}
\begin{enumerate}[topsep=0.5pt, partopsep=0.5pt, itemsep=0.5pt, parsep=0.5pt, label=\protect\circled{blue!40}]
    \item \textbf{Outcome} \\ \textit{(PECO)}
\end{enumerate}
\end{enumerate}

\subsection{Population subtree \label{app:pop}}

\begin{enumerate}[topsep=0.5pt, partopsep=0.5pt, itemsep=0.5pt, parsep=0.5pt,before=\color{RoyalBlue},label=\protect\circled{blue!80}]
\footnotesize
\item \textbf{Population}
\begin{enumerate}[topsep=0.5pt, partopsep=0.5pt, itemsep=0.5pt, parsep=0.5pt, label=\protect\circled{blue!40}]
    \item \textbf{Anatomic Structure, System, or Substance} \\ \textit{(NCI Thesaurus, ID: C12219)}
    \item \textbf{Digestive System} \\ \textit{(MeSH, ID: A03)}
    \item \textbf{Respiratory System} \\ \textit{(MeSH, ID: A04)}
    \item \textbf{Urogenital System} \\ \textit{(MeSH, ID: A05)}
    \item \textbf{Endocrine System} \\ \textit{(MeSH, ID: A06)}
    \item \textbf{Cardiovascular System} \\ \textit{(MeSH, ID: A07)}
    \item \textbf{Nervous System} \\ \textit{(MeSH, ID: A08)}
    \item \textbf{Tissues} \\ \textit{(MeSH, ID: A10)}
    \item \textbf{Cells} \\ \textit{(MeSH, ID: A11)}
    \item \textbf{Stomatognathic System} \\ \textit{(MeSH, ID: A14)}
    \item \textbf{Hemic and Immune Systems} \\ \textit{(MeSH, ID: A15)}
    \item \textbf{Enzymes and Coenzymes} \\ \textit{(MeSH, ID: D08)}
    \item \textbf{Biological substance (substance)} \\ \textit{(SNOMED CT, ID: 115668003)}
    \item \textbf{Body structure (body structure)} \\ \textit{(SNOMED CT, ID: 123037004)}
    \item \textbf{Observable entity (observable entity)} \\ \textit{(SNOMED CT, ID: 363787002)}
    \item \textbf{Animal} \\ \textit{(PECO)}
    \begin{enumerate}[topsep=0.5pt, partopsep=0.5pt, itemsep=0.5pt, parsep=0.5pt, label=\protect\circled{blue!10}]
        \item \textbf{Animals} \\ \textit{(MeSH, ID: B01.050)}
        \item \textbf{Kingdom Animalia (organism)} \\ \textit{(SNOMED CT, ID: 387961004)}
    \end{enumerate}
    \item \textbf{Human} \\ \textit{(PECO)}
    \begin{enumerate}[topsep=0.5pt, partopsep=0.5pt, itemsep=0.5pt, parsep=0.5pt, label=\protect\circled{blue!10}]
        \item \textbf{Humans} \\ \textit{(MeSH, ID: B01.050.150.900.649.801.400.112.400.400)}
        \item \textbf{Homo sapiens (organism)} \\ \textit{(SNOMED CT, ID: 337915000)}
    \end{enumerate}
    \item \textbf{Organism} \\ \textit{(PECO)}
    \begin{enumerate}[topsep=0.5pt, partopsep=0.5pt, itemsep=0.5pt, parsep=0.5pt, label=\protect\circled{blue!10}]
        \item \textbf{Anatomic Structure, System, or Substance} \\ \textit{(NCI Thesaurus, ID: C22188)}
        \item \textbf{Organism (organism)} \\ \textit{(SNOMED CT, ID: 410607006)}
    \end{enumerate}
    \item \textbf{Person Group} \\ \textit{(PECO)}
    \begin{enumerate}[topsep=0.5pt, partopsep=0.5pt, itemsep=0.5pt, parsep=0.5pt, label=\protect\circled{blue!10}]
        \item \textbf{Population Group} \\ \textit{(NCI Thesaurus, ID: C17005)}
        \item \textbf{Persons} \\ \textit{(MeSH, ID: M01)}
        \item \textbf{Person (person)} \\ \textit{(SNOMED CT, ID: 125676002)}
        \item \textbf{Age Classes} \\ \textit{(EFSA DCF, ID: AGECLS)}
        \item \textbf{Labour status referred to a person (not applicable in case of children)} \\ \textit{(EFSA DCF, ID: LABOR)}
    \end{enumerate}
    \item \textbf{Plant} \\ \textit{(PECO)}
    \begin{enumerate}[topsep=0.5pt, partopsep=0.5pt, itemsep=0.5pt, parsep=0.5pt, label=\protect\circled{blue!10}]
        \item \textbf{whole plant} \\ \textit{(FoodOn, ID: PO:0000003)}
        \item \textbf{Kingdom Plantae (organism)} \\ \textit{(SNOMED CT, ID: 31006001)}
        \item \textbf{Plants} \\ \textit{(MeSH, ID: B01.650)}
    \end{enumerate}
    \item \textbf{Population Characteristic} \\ \textit{(PECO)}
    \begin{enumerate}[topsep=0.5pt, partopsep=0.5pt, itemsep=0.5pt, parsep=0.5pt, label=\protect\circled{blue!10}]
        \item \textbf{Personal Attribute} \\ \textit{(NCI Thesaurus, ID: C19332)}
        \item \textbf{Population Characteristics} \\ \textit{(MeSH, ID: N01)}
    \end{enumerate}
    \item \textbf{Animal-age-class} \\ \textit{(EFSA DCF, ID: MTXanimage)}
    \item \textbf{Generic-term} \\ \textit{(EFSA DCF, ID:MTXgen)}
    \item \textbf{Gender} \\ \textit{(EFSA DCF, ID:MTXgender)}
    \item \textbf{Host-sampled} \\ \textit{(EFSA DCF, ID:MTXhostsampled)}
    \item \textbf{Process} \\ \textit{(EFSA DCF, ID:MTXprocess)}
    \item \textbf{Production-method} \\ \textit{(EFSA DCF, ID:MTXprod)}
    \item \textbf{Reproductive-level} \\ \textit{(EFSA DCF, ID:MTXreplev)}
    \item \textbf{Source} \\ \textit{(EFSA DCF, ID:MTXsource)}
\end{enumerate}
\end{enumerate}

\subsection{Exposure subtree \label{app:exp}}

\begin{enumerate}[topsep=0.5pt, partopsep=0.5pt, itemsep=0.5pt, parsep=0.5pt,before=\color{RoyalBlue},label=\protect\circled{blue!80}]
\footnotesize
\item \textbf{Exposure}
\begin{enumerate}[topsep=0.5pt, partopsep=0.5pt, itemsep=0.5pt, parsep=0.5pt, label=\protect\circled{blue!40}]
    \item \textbf{Medium} \\ \textit{(PECO)}
    \begin{enumerate}[topsep=0.5pt, partopsep=0.5pt, itemsep=0.5pt, parsep=0.5pt, label=\protect\circled{blue!10}]
        \item \textbf{role} \\ \textit{(ChEBI, ID: 50906)}
        \item \textbf{food material} \\ \textit{(FoodOn, ID: 00002403)}
        \item \textbf{Heterocyclic Compounds} \\ \textit{(MeSH, ID: D03)}
        \item \textbf{FOODEXs} \\ \textit{(EFSA DCF, ID: FOODEX)}
        \item \textbf{Function of the food additive in the foodstuff} \\ \textit{(EFSA DCF, ID: FUNC)}
        \item \textbf{Packaging of the product} \\ \textit{(EFSA DCF, ID: PRODPAC)}
        \item \textbf{chemical entity} \\ \textit{(ChEBI, ID: 24431)}
        \item \textbf{Food and Beverages} \\ \textit{(MeSH, ID: J02)}
        \item \textbf{Alcohol-content} \\ \textit{(EFSA DCF, ID: MTXalcohol)}
        \item \textbf{Extent-of-cooking} \\ \textit{(EFSA DCF, ID: MTXcookext)}
        \item \textbf{Dough-Mass} \\ \textit{(EFSA DCF, ID: MTXdough)}
        \item \textbf{Fat-content} \\ \textit{(EFSA DCF, ID: MTXfat)}
        \item \textbf{Fortification-agent} \\ \textit{(EFSA DCF, ID: MTXfort)}
        \item \textbf{Purpose-of-raising} \\ \textit{(EFSA DCF, ID: MTXfpurpose)}
        \item \textbf{Ingredient} \\ \textit{(EFSA DCF, ID: MTXingred)}
        \item \textbf{Legislative-classes} \\ \textit{(EFSA DCF, ID: MTXlegis)}
        \item \textbf{Surrounding-medium} \\ \textit{(EFSA DCF, ID: MTXmedium)}
        \item \textbf{Packaging-format} \\ \textit{(EFSA DCF, ID: MTXpackformat)}
        \item \textbf{Packaging-material} \\ \textit{(EFSA DCF, ID: MTXpackmat)}
        \item \textbf{Part-nature} \\ \textit{(EFSA DCF, ID: MTXpart)}
        \item \textbf{Part-consumed-analysed} \\ \textit{(EFSA DCF, ID: MTXpartcon)}
        \item \textbf{Preparation-production-place} \\ \textit{(EFSA DCF, ID: MTXplace)}
        \item \textbf{Qualitative-info} \\ \textit{(EFSA DCF, ID: MTXqual)}
        \item \textbf{Source-commodities} \\ \textit{(EFSA DCF, ID: MTXracsource)}
        \item \textbf{Reporting hierarchy} \\ \textit{(EFSA DCF, ID: MTXreport)}
        \item \textbf{Risky-Ingredient} \\ \textit{(EFSA DCF, ID: MTXriskingred)}
        \item \textbf{Physical-state} \\ \textit{(EFSA DCF, ID: MTXstate)}
        \item \textbf{Sweetening-agent} \\ \textit{(EFSA DCF, ID: MTXsweet)}
        \item \textbf{Target-consumer} \\ \textit{(EFSA DCF, ID: MTXtargcon)}
        \item \textbf{Intended-use} \\ \textit{(EFSA DCF, ID: MTXuse)}
    \end{enumerate}
    \item \textbf{Risk Factor} \\ \textit{(PECO)}
    \begin{enumerate}[topsep=0.5pt, partopsep=0.5pt, itemsep=0.5pt, parsep=0.5pt, label=\protect\circled{blue!10}]
        \item \textbf{Drug, Food, Chemical or Biomedical Material} \\ \textit{(NCI Thesaurus, ID: C1908)}
        \item \textbf{Fungi} \\ \textit{(MeSH, ID: B01.300)}
        \item \textbf{Bacteria} \\ \textit{(MeSH, ID: B03)}
        \item \textbf{Viruses} \\ \textit{(MeSH, ID: B04)}
        \item \textbf{Inorganic Chemicals} \\ \textit{(MeSH, ID: D01)}
        \item \textbf{Organic Chemicals} \\ \textit{(MeSH, ID: D02)}
        \item \textbf{Hormones, Hormone Substitutes, and Hormone Antagonists} \\ \textit{(MeSH, ID: D06)}
        \item \textbf{Biological Factors} \\ \textit{(MeSH, ID: D23)}
        \item \textbf{Chemical Actions and Uses} \\ \textit{(MeSH, ID: D27)}
        \item \textbf{Substance (substance)} \\ \textit{(SNOMED CT, ID: 105590001)}
        \item \textbf{Additives food} \\ \textit{(EFSA DCF, ID: ADDFOOD)}
        \item \textbf{Plants} \\ \textit{(MeSH, ID: B01.650)}
        \item \textbf{food material} \\ \textit{(FoodOn, ID: 00002403)}
        \item \textbf{chemical entity} \\ \textit{(ChEBI, ID: 24431)}
        \item \textbf{Food and Beverages} \\ \textit{(MeSH, ID: J02)}
        \item \textbf{Alcohol-content} \\ \textit{(EFSA DCF, ID: MTXalcohol)}
        \item \textbf{Extent-of-cooking} \\ \textit{(EFSA DCF, ID: MTXcookext)}
        \item \textbf{Dough-Mass} \\ \textit{(EFSA DCF, ID: MTXdough)}
        \item \textbf{Fat-content} \\ \textit{(EFSA DCF, ID: MTXfat)}
        \item \textbf{Fortification-agent} \\ \textit{(EFSA DCF, ID: MTXfort)}
        \item \textbf{Purpose-of-raising} \\ \textit{(EFSA DCF, ID: MTXfpurpose)}
        \item \textbf{Ingredient} \\ \textit{(EFSA DCF, ID: MTXingred)}
        \item \textbf{Legislative-classes} \\ \textit{(EFSA DCF, ID: MTXlegis)}
        \item \textbf{Surrounding-medium} \\ \textit{(EFSA DCF, ID: MTXmedium)}
        \item \textbf{Packaging-format} \\ \textit{(EFSA DCF, ID: MTXpackformat)}
        \item \textbf{Packaging-material} \\ \textit{(EFSA DCF, ID: MTXpackmat)}
        \item \textbf{Part-nature} \\ \textit{(EFSA DCF, ID: MTXpart)}
        \item \textbf{Part-consumed-analysed} \\ \textit{(EFSA DCF, ID: MTXpartcon)}
        \item \textbf{Preparation-production-place} \\ \textit{(EFSA DCF, ID: MTXplace)}
        \item \textbf{Qualitative-info} \\ \textit{(EFSA DCF, ID: MTXqual)}
        \item \textbf{Source-commodities} \\ \textit{(EFSA DCF, ID: MTXracsource)}
        \item \textbf{Reporting hierarchy} \\ \textit{(EFSA DCF, ID: MTXreport)}
        \item \textbf{Risky-Ingredient} \\ \textit{(EFSA DCF, ID: MTXriskingred)}
        \item \textbf{Physical-state} \\ \textit{(EFSA DCF, ID: MTXstate)}
        \item \textbf{Sweetening-agent} \\ \textit{(EFSA DCF, ID: MTXsweet)}
        \item \textbf{Target-consumer} \\ \textit{(EFSA DCF, ID: MTXtargcon)}
        \item \textbf{Intended-use} \\ \textit{(EFSA DCF, ID: MTXuse)}
    \end{enumerate}
    \item \textbf{Route} \\ \textit{(PECO)}
    \begin{enumerate}[topsep=0.5pt, partopsep=0.5pt, itemsep=0.5pt, parsep=0.5pt, label=\protect\circled{blue!10}]
        \item \textbf{Intake} \\ \textit{(NCI Thesaurus, ID: C25538)}
        \item \textbf{Nutritional observable (observable entity)} \\ \textit{(SNOMED CT, ID: 364393001)}
        \item \textbf{Route of exposure based on OECD harmonised templates} \\ \textit{(EFSA DCF, ID: ROUTE\_EXP)}        
    \end{enumerate}
\end{enumerate}
\end{enumerate}

\subsection{Outcome subtree \label{app:out}}

\begin{enumerate}[topsep=0.5pt, partopsep=0.5pt, itemsep=0.5pt, parsep=0.5pt,before=\color{RoyalBlue},label=\protect\circled{blue!80}]
\footnotesize
\item \textbf{Outcome}
\begin{enumerate}[topsep=0.5pt, partopsep=0.5pt, itemsep=0.5pt, parsep=0.5pt, label=\protect\circled{blue!40}]
    \item \textbf{Exposure Result} \\ \textit{(PECO)}
    \begin{enumerate}[topsep=0.5pt, partopsep=0.5pt, itemsep=0.5pt, parsep=0.5pt, label=\protect\circled{blue!10}]
        \item \textbf{Biological Process} \\ \textit{(NCI Thesaurus, ID: C17828)}
        \item \textbf{Disease, Disorder or Finding} \\ \textit{(NCI Thesaurus, ID: C7057)}
        \item \textbf{Disease (disorder)} \\ \textit{(SNOMED CT, ID: 64572001)}
        \item \textbf{Basic effect} \\ \textit{(EFSA DCF, ID: BASIC\_EFFECT)}
        \item \textbf{Diseases} \\ \textit{(PECO)}
        \begin{enumerate}[topsep=0.5pt, partopsep=0.5pt, itemsep=0.5pt, parsep=0.5pt, label=\protect\circled{blue!5}]
            \item \textbf{Bacterial Infections and Mycoses} \\ \textit{(MeSH, ID: C01)}
            \item \textbf{Virus Diseases} \\ \textit{(MeSH, ID: C02)}
            \item \textbf{Parasitic Diseases} \\ \textit{(MeSH, ID: C03)}
            \item \textbf{Neoplasms} \\ \textit{(MeSH, ID: C04)}
            \item \textbf{Musculoskeletal Diseases} \\ \textit{(MeSH, ID: C05)}
            \item \textbf{Digestive System Diseases} \\ \textit{(MeSH, ID: C06)}
            \item \textbf{Stomatognathic Diseases} \\ \textit{(MeSH, ID: C07)}
            \item \textbf{Respiratory Tract Diseases} \\ \textit{(MeSH, ID: C08)}
            \item \textbf{Otorhinolaryngologic Diseases} \\ \textit{(MeSH, ID: C09)}
            \item \textbf{Nervous System Diseases} \\ \textit{(MeSH, ID: C10)}
            \item \textbf{Eye Diseases} \\ \textit{(MeSH, ID: C11)}
            \item \textbf{Male Urogenital Diseases} \\ \textit{(MeSH, ID: C12)}
            \item \textbf{Female Urogenital Diseases and Pregnancy Complications} \\ \textit{(MeSH, ID: C13)}
            \item \textbf{Cardiovascular Diseases} \\ \textit{(MeSH, ID: C14)}
            \item \textbf{Hemic and Lymphatic Diseases} \\ \textit{(MeSH, ID: C15)}
            \item \textbf{Congenital, Hereditary, and Neonatal Diseases and Abnormalities} \\ \textit{(MeSH, ID: C16)}
            \item \textbf{Skin and Connective Tissue Diseases} \\ \textit{(MeSH, ID: C17)}
            \item \textbf{Nutritional and Metabolic Diseases} \\ \textit{(MeSH, ID: C18)}
            \item \textbf{Endocrine System Diseases} \\ \textit{(MeSH, ID: C19)}
            \item \textbf{Immune System Diseases} \\ \textit{(MeSH, ID: C20)}
            \item \textbf{Disorders of Environmental Origin} \\ \textit{(MeSH, ID: C21)}
            \item \textbf{Pathological Conditions, Signs and Symptoms} \\ \textit{(MeSH, ID: C23)}
            \item \textbf{Chemically-Induced Disorders} \\ \textit{(MeSH, ID: C25)}
        \end{enumerate}
        \item \textbf{Classification of critical effect according to toxicity target (Owens 2002 )} \\ \textit{(EFSA DCF, ID: TOXICITY)}
    \end{enumerate}
    \item \textbf{Influenced Organ or System} \\ \textit{(PECO)}
    \begin{enumerate}[topsep=0.5pt, partopsep=0.5pt, itemsep=0.5pt, parsep=0.5pt, label=\protect\circled{blue!10}]
        \item \textbf{Metabolic Phenomena} \\ \textit{(MeSH, ID: G03)}
        \item \textbf{Cell Physiological Phenomena} \\ \textit{(MeSH, ID: G04)}
        \item \textbf{Genetic Phenomena} \\ \textit{(MeSH, ID: G05)}
        \item \textbf{Physiological Phenomena} \\ \textit{(MeSH, ID: G07)}
        \item \textbf{Clinical finding (finding)} \\ \textit{(SNOMED CT, ID: 404684003)}
        \item \textbf{Target tissues} \\ \textit{(EFSA DCF, ID: TARGET\_TISSUE)}
    \end{enumerate}
\end{enumerate}
\end{enumerate}

\subsection{Study subtree \label{app:study}}

\begin{enumerate}[topsep=0.5pt, partopsep=0.5pt, itemsep=0.5pt, parsep=0.5pt,before=\color{RoyalBlue},label=\protect\circled{blue!80}]
\footnotesize
\item \textbf{Study}
\begin{enumerate}[topsep=0.5pt, partopsep=0.5pt, itemsep=0.5pt, parsep=0.5pt, label=\protect\circled{blue!40}]
    \item \textbf{Chemical-Induced Change} \\ \textit{(NCI Thesaurus, ID: C22494)}
    \item \textbf{Investigate Techniques} \\ \textit{(MeSH, ID: E05)}
    \item \textbf{Scientific reference classification provided by Agroscope} \\ \textit{(EFSA DCF, ID: REF\_TYPE)}
    \item \textbf{Test guideline based on OECD harmonised templates} \\ \textit{(EFSA DCF, ID: GUIDELINE)}
    \item \textbf{Toxicity Tests} \\ \textit{(MeSH, ID: D018675)}
    \item \textbf{Toxicology tests using OECD harmonised template terms} \\ \textit{(EFSA DCF, ID:TEST\_TYPE)}
    \item \textbf{Study Protocol} \\ \textit{(NCI Thesaurus, ID: C70817)}
\end{enumerate}
\end{enumerate}

\section{Examples of PECO questions}
\label{suppQuestions}

\noindent {\it Question 1.} {\bf Is there a dose-response relationship between chemical polybrominated diphenyl and liver toxicity in humans?}

Using SNOMED CT dictionary, we obtained 38 paths which resulted in the following shortened paths:
\begin{Verbatim}[commandchars=\\\{\}, codes={\catcode`$=3\catcode`^=7}]
\textcolor{Green}{75478009,Poisoning (disorder) $\to$} \textcolor{Green!60}{404684003,Clinical} 
\textcolor{Green!60}{finding (finding)} \textcolor{Blue}{$\to$ Outcome }

\textcolor{Green}{337915000,Homo sapiens (organism) $\to$} \textcolor{Green!60}{410607006,Organism} 
\textcolor{Green!60}{(organism)} \textcolor{Blue}{$\to$ Population }

\textcolor{Green}{75478009,Poisoning (disorder) $\to$} \textcolor{Green!60}{64572001,Disease} 
\textcolor{Green!60}{(disorder)}  \textcolor{Blue}{$\to$ Outcome }

\textcolor{Green}{10200004,Liver structure (body structure) $\to$}
\textcolor{Green!60}{123037004,Body  structure (body structure)} \textcolor{Blue}{$\to$ Population }
\end{Verbatim}


Using a similar analysis with the MeSH dictionary, the following assignments were obtained:
\begin{Verbatim}[commandchars=\\\{\}, codes={\catcode`$=3\catcode`^=7}]
\textcolor{Green}{D006801,Humans $\to$} \textcolor{Green!60}{B01.050,Animals} \textcolor{Blue}{$\to$ Population }

\textcolor{Green}{C010574,diphenyl $\to$} \textcolor{Green!60}{D02,Organic Chemicals} \textcolor{Blue}{$\to$ Exposure}

\textcolor{Green}{B01.050.150.900.649.801.400.112.400.400,Humans $\to$ }
\textcolor{Green!60}{B01.050,Animals} \textcolor{Blue}{$\to$ Population}

\textcolor{Green}{D008099,Liver $\to$} \textcolor{Green!60}{A03,Digestive System} \textcolor{Blue}{$\to$ Population}

\textcolor{Green}{D006801,Humans $\to$}
\textcolor{Green!60}{B01.050.150.900.649.801.400.112.400.400,Humans}
 \textcolor{Blue}{$\to$ Population}

\end{Verbatim}

For NCI Thesaurus:
\begin{Verbatim}[commandchars=\\\{\}, codes={\catcode`$=3\catcode`^=7}]
\textcolor{Green}{C60581,Rat Liver $\to$} \textcolor{Green!60}{C22188,Experimental Organism} 
\textcolor{Green!60}{Anatomical Concept} \textcolor{Blue}{$\to$ Population}

\textcolor{Green}{C22515,Mouse Liver $\to$} \textcolor{Green!60}{C22188,Experimental Organism}
\textcolor{Green!60}{Anatomical Concept} \textcolor{Blue}{$\to$ Population}

\textcolor{Green}{C22494,Chemical-Induced Change $\to$} \textcolor{Green!60}{C22494,Chemical-}
\textcolor{Green!60}{Induced Change} \textcolor{Blue}{$\to$ Study}

\textcolor{Green}{C12392,Liver $\to$} \textcolor{Green!60}{C12219,Anatomic Structure, System,} 
\textcolor{Green!60}{or Substance} \textcolor{Blue}{$\to$ Population}

\textcolor{Green}{C27990,Toxicity $\to$} \textcolor{Green!60}{C7057,Disease, Disorder or} 
\textcolor{Green!60}{Finding} \textcolor{Blue}{$\to$ Outcome}
\end{Verbatim}

For FoodOn:
\begin{Verbatim}[commandchars=\\\{\}, codes={\catcode`$=3\catcode`^=7}]
\textcolor{Green}{CHEBI:17097,biphenyl $\to$} \textcolor{Green!60}{CHEBI:24431,chemical entity}
 \textcolor{Blue}{$\to$ Exposure}
 
\textcolor{Green}{CHEBI:17097,biphenyl $\to$} \textcolor{Green!60}{FOODON:00002403,food material}
 \textcolor{Blue}{$\to$ Exposure}
 
\textcolor{Green}{FOODON:03309772,liver (whole) $\to$}  \textcolor{Green!60}{FOODON:00002403,food }
\textcolor{Green}{material} \textcolor{Blue}{$\to$ Exposure}
\end{Verbatim}

No one concept of DCF--EFSA, and ChEBI ontologies was found.

\noindent {\it Question 2.} {\bf Adverse effects of caffeine consumption in healthy adults, pregnant women, adolescents, and children.}

For SNOMED CT the assignments are as follows:

\begin{Verbatim}[commandchars=\\\{\}, codes={\catcode`$=3\catcode`^=7}]
\textcolor{Green}{22396007,Adolescence (finding) $\to$} \textcolor{Green!60}{404684003,Clinical }
\textcolor{Green!60}{finding (finding)} \textcolor{Blue}{$\to$ Outcome}

\textcolor{Green}{102512003,Well adult (finding) $\to$} \textcolor{Green!60}{404684003,Clinical }
\textcolor{Green!60}{finding (finding)} \textcolor{Blue}{$\to$ Outcome}
\end{Verbatim}

For ChEBI the assignments are as follows:

\begin{Verbatim}[commandchars=\\\{\}, codes={\catcode`$=3\catcode`^=7}]
\textcolor{Green}{CHEBI:27732,caffeine $\to$} \textcolor{Green!60}{CHEBI:24431,chemical entity}
 \textcolor{Blue}{$\to$ Exposure}
\end{Verbatim}

For MeSH the assignments are as follows:
\begin{Verbatim}[commandchars=\\\{\}, codes={\catcode`$=3\catcode`^=7}]
\textcolor{Green}{M01.975.807,Pregnant Women $\to$} \textcolor{Green!60}{M01,Persons} \textcolor{Blue}{$\to$ Population}

\textcolor{Green}{D03.132.960.175,Caffeine $\to$} \textcolor{Green!60}{D03,Heterocyclic Compounds}
 \textcolor{Blue}{$\to$ Exposure}
 
\textcolor{Green}{M01.060.116,Adult $\to$} \textcolor{Green!60}{M01,Persons} \textcolor{Blue}{$\to$ Population}

\textcolor{Green}{M01.060.057,Adolescent $\to$} \textcolor{Green!60}{M01,Persons} \textcolor{Blue}{$\to$ Population}
\end{Verbatim}

For NCI Thesaurus the assignments are as follows:
\begin{Verbatim}[commandchars=\\\{\}, codes={\catcode`$=3\catcode`^=7}]
\textcolor{Green}{C328,Caffeine $\to$} \textcolor{Green!60}{C1908,Drug, Food, Chemical or }
\textcolor{Green!60}{Biomedical Material} \textcolor{Blue}{$\to$ Exposure}

\textcolor{Green}{C73435,Gravida $\to$} \textcolor{Green!60}{C19332,Personal Attribute}
 \textcolor{Blue}{$\to$ Population}
 
\textcolor{Green}{C124295,Pregnant $\to$} \textcolor{Green!60}{C7057,Disease, Disorder or }
\textcolor{Green!60}{Finding} \textcolor{Blue}{$\to$ Outcome}

\textcolor{Green}{C66715,Consumption $\to$} \textcolor{Green!60}{C17828,Biological Process}
\textcolor{Blue}{$\to$ Outcome}
 
\textcolor{Green}{C41332,Adverse Reaction $\to$} \textcolor{Green!60}{C7057,Disease, Disorder} 
\textcolor{Green!60}{or Finding} \textcolor{Blue}{$\to$ Outcome}

\textcolor{Green}{C27954,Adolescent $\to$} \textcolor{Green!60}{C17005,Population Group}
\textcolor{Blue}{$\to$ Population}
 
\textcolor{Green}{C16423,Child $\to$} \textcolor{Green!60}{C17005,Population Group}
\textcolor{Blue}{$\to$ Population}
 
\textcolor{Green}{C17600,Adult $\to$} \textcolor{Green!60}{C17005,Population Group}
\textcolor{Blue}{$\to$ Population}
\end{Verbatim}

For FoodOn the assignments are as follows:
\begin{Verbatim}[commandchars=\\\{\}, codes={\catcode`$=3\catcode`^=7}]
\textcolor{Green}{CHEBI:27732,caffeine $\to$} \textcolor{Green!60}{CHEBI:24431,chemical entity}
\textcolor{Blue}{$\to$ Exposure}
 
\textcolor{Green}{CHEBI:27732,caffeine $\to$} \textcolor{Green!60}{FOODON:00002403,food material}
\textcolor{Blue}{$\to$ Exposure}
\end{Verbatim}

For DCF--EFSA the following relations were identified:
\begin{Verbatim}[commandchars=\\\{\}, codes={\catcode`$=3\catcode`^=7}]
\textcolor{Green}{A0EVK,Caffeine -} \textcolor{Green!60}{MTXreport,Reporting hierarchy} \textcolor{Blue}{$\to$ Exposure}
\textcolor{Green}{A0EVK,Caffeine -} \textcolor{Green!60}{MTXfort,Fortification-agent} \textcolor{Blue}{$\to$ Exposure}
\textcolor{Green}{A0EVK,Caffeine -} \textcolor{Green!60}{MTX,MTX} \textcolor{Blue}{$\to$ Exposure}
\textcolor{Green}{A0EVK,Caffeine -} \textcolor{Green!60}{MTXingred,Ingredient} \textcolor{Blue}{$\to$ Exposure}
\textcolor{Green}{A18GE,Adult -} \textcolor{Green!60}{MTX,MTX} \textcolor{Blue}{$\to$ Exposure}
\textcolor{Green}{A18GE,Adult -} \textcolor{Green!60}{MTXanimage,Animal-age-class} \textcolor{Blue}{$\to$ Population}
\end{Verbatim}
\section{Structure of PECO ontology}
\begin{figure*}
    \centering
    \includegraphics[width=\linewidth]{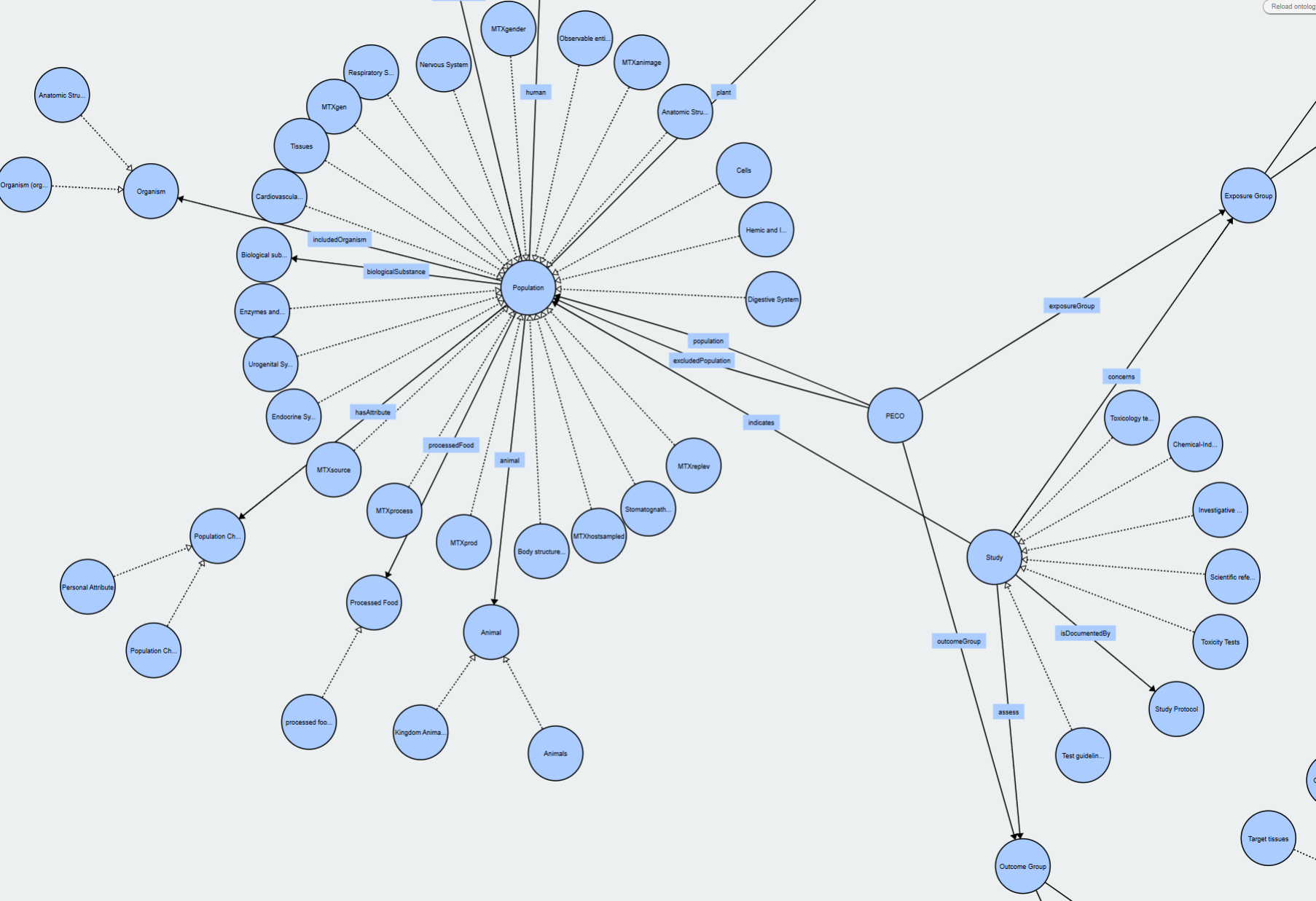}
    \caption{Classes concerning the population description and our mappings to the known ontologies.}
    \label{fig:population-vis}
\end{figure*}
\begin{figure*}
    \centering
    \includegraphics[width=\linewidth]{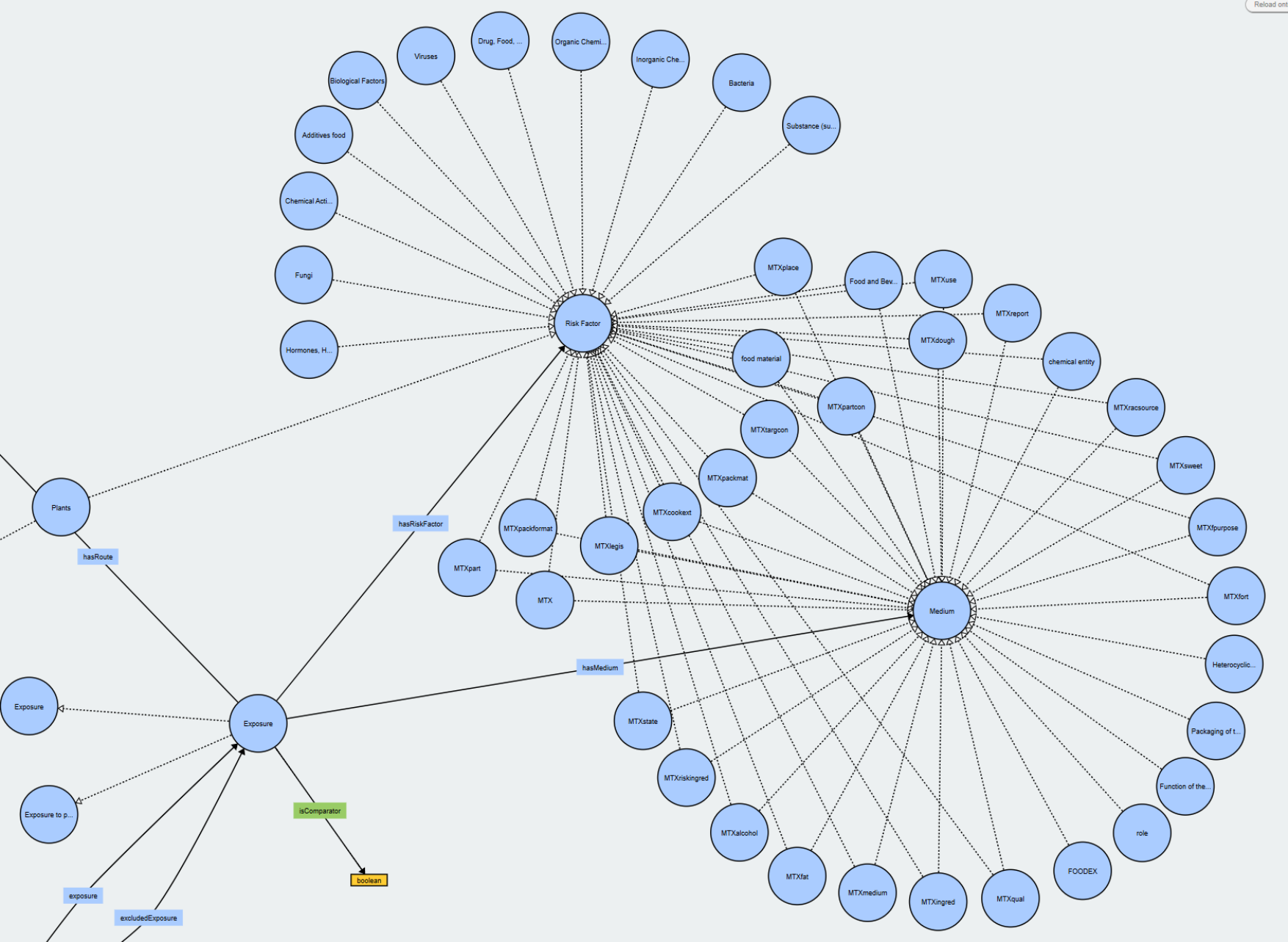}
    \caption{Classes related to Exposure concept description and our mappings to the known ontologies.}
    \label{fig:exposure-vis}
\end{figure*}
\begin{figure*}
    \centering
    \includegraphics[width=\linewidth]{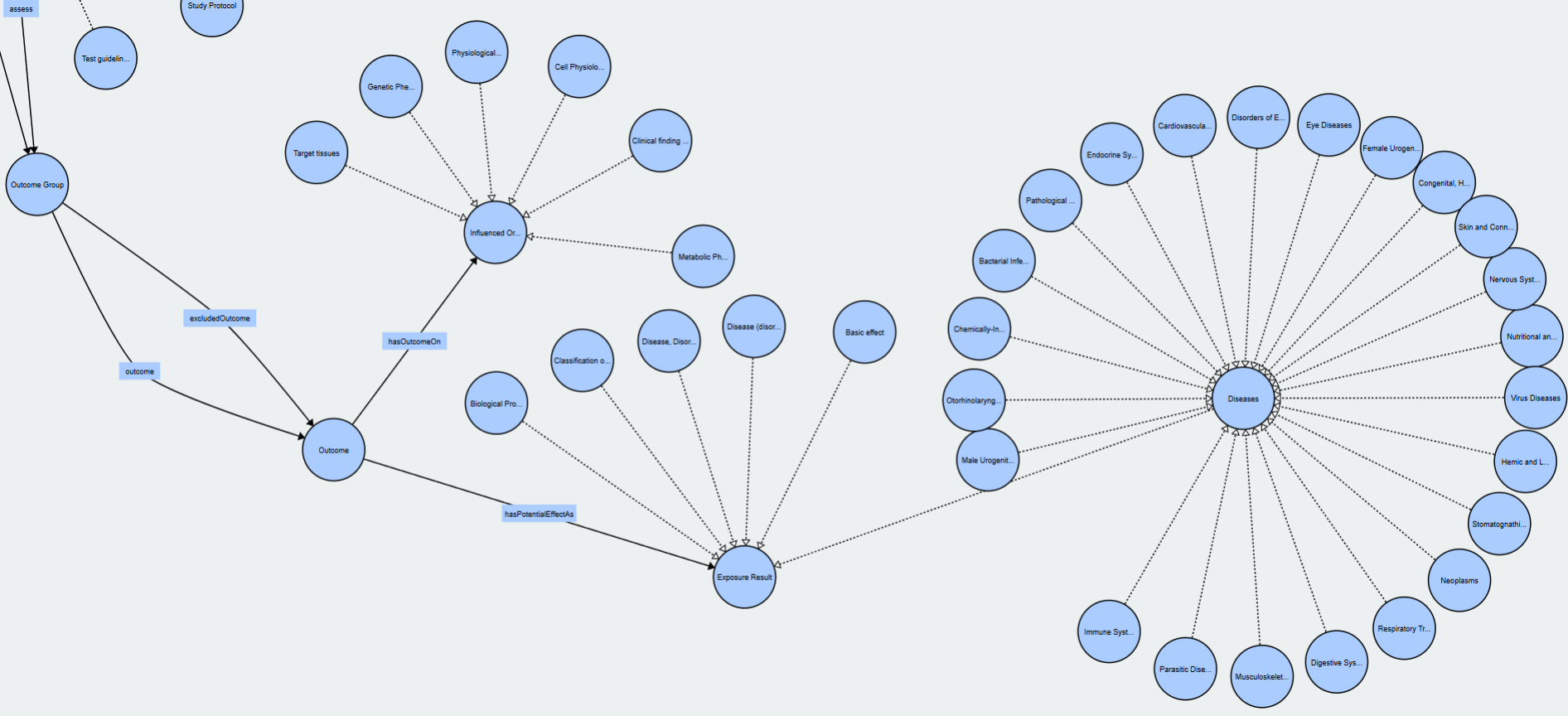}
    \caption{Classes related to Outcome concept description and our mappings to the known ontologies.}
    \label{fig:outcome-vis}
\end{figure*}




\end{document}